\documentclass[preprint,12pt]{elsarticle}
\usepackage{amsmath,amssymb}
\usepackage{graphicx}
\usepackage{booktabs}
\usepackage{siunitx}
\usepackage{xcolor}
\usepackage[colorlinks=true,linkcolor=blue,citecolor=blue,urlcolor=blue]{hyperref}
\usepackage{algorithm,algpseudocode}

\graphicspath{{figures/}}

\newcommand{\Dt}{\Delta}
\newcommand{\dt}{\delta t}
\journal{Electrochimica Acta}

\begin{document}

\begin{frontmatter}

\title{No Training Required: Multiple Time Stepping with Field-blind Universal MLIPs for \textit{ab initio} Molecular Dynamics of Electrified Interfaces}

\author[dtu]{Davide Tisi\corref{cor1}}
\ead{davti@dtu.dk}
\cortext[cor1]{Corresponding author}
\author[dtu,dtu2]{Renata Sechi}
\author[dtu]{Adem R. N. Aouichaoui} 
\author[dtu2]{Klaus B. Møller}
\author[dtu]{Heine A. Hansen}
\author[dtu]{Arghya Bhowmik} 
\author[dtu]{Ivano E. Castelli}
\affiliation[dtu]{organization={Department of Energy Conversion and Storage, Technical University of Denmark},
            city={Kongens Lyngby}, postcode={2800}, country={Denmark}}
\affiliation[dtu2]{organization={Department of Chemistry, Technical University of Denmark},
            city={Kongens Lyngby}, postcode={2800}, country={Denmark}}

\begin{abstract}
\textit{Ab initio} molecular dynamics (AIMD) simulations at constant electrode potential describe electrified solid--liquid interfaces from first principles; however, their computational demand limits trajectory lengths to tens of picoseconds. In this work, we accelerate AIMD simulations of charged interfaces with reversible multiple time stepping. The electrode charge in the AIMD simulations fluctuates around an average value following the fluctuation–dissipation theorem (FDT), and it is screened by the solvated jellium (SJ) method (FDT-SJM).  A universal machine-learned interatomic potential (PET-MAD), used without any fine-tuning and unaware of the electrode charge and potential, provides the fast force evaluation at a \SI{0.5}{fs} inner step. The FDT-SJM first-principles calculation is performed only every outer step $\Dt$, it performs the slow force correction and the electrode potential, and the excess charge is propagated with the FDT equation.   The Au(111)/water interface was studied at $-0.84$ and \SI{0.76}{V} versus the standard hydrogen electrode (SHE) with AIMD; the MTS simulations with PET-MAD  with the same setup, spacing the same range of potentials, with outer steps of \SI{3}{fs} speed up the calculations up to 5x over  AIMD.
The PET-MAD mean charge and the water density, orientation and O--O pair
correlation agree within the spread of independent runs, and the double-layer capacitance agrees with published AIMD literature for Au(111). We also derive an energy-balance diagnostic appropriate for constant-charge SJM forces with stochastic charge updates and use it, together with fixed-charge microcanonical tests, to define an acceptance criterion for $\Dt$.

\end{abstract}


\end{frontmatter}

\section{Introduction}
The electrolyte double layer forms at the interfacial region between an electrode and electrolyte \cite{10.1021/acs.chemrev.2c00097, 10.1021/acsami.5c16907}; its complex structure and dynamics control the kinetics of electrocatalytic reactions, and first-principles simulations at controlled electrode potential present a direct route to understand its mechanisms and details \cite{gross2022}. A vast range of approaches exists for charging the interface and thus for evaluating the grand-canonical energy within density-functional theory (DFT) \cite{10.1021/acs.jctc.4c00671, doi:10.26434/chemrxiv.15009242/v1}. They differ mainly in (a) whether the potential is applied in a static or dynamic description and (b) how the supercell charge neutrality is achieved.

The computational hydrogen electrode (CHE) \cite{norskov2004origin} is a thermodynamic cycle that relates the chemical potential of a proton--electron pair to that of H$_2$ at \SI{0}{V} versus the reversible hydrogen electrode, so that the free energy of each proton--electron transfer step shifts by $-eU$ with the electrode potential, and with pH and temperature through the reference scale. It is most often combined with static DFT calculations of adsorption energies and surface phase diagrams~\cite{RENDONCALLE2018158, liao2026selective, bondarenko2011pt, ZHANG2026101947,hansen_surface_2008}, but it has also been combined with molecular dynamics of explicit water--metal interfaces \cite{kristoffersen_oh_2018,qin_cation-coordinated_2023}. In both cases the potential enters only through the free energy of the transferred proton--electron pair, the interface itself is simulated in a neutral cell, so the capacitive response of the double layer, and the change of the interfacial structure with the potential, are not included. Field effects can be added \textit{a posteriori} through the dipole moment and polarizability of the adsorbates \cite{karlberg_estimations_2007}.
Grand-canonical extensions of the CHE method include the effect of pH and of the interfacial charge on adsorbate phases \cite{Hangaard2016}, but they still describe static configurations and treat the response of the double layer only approximately. To fully recover the capacitive response of the double-layer structure, we need to explicitly charge the slab, either through extrapolation of constant-charge calculations\cite{chan2015} or through fully grand-canonical DFT, where the electron number is adjusted self-consistently to a target Fermi level \cite{melander2019grand, 10.1063/1.4978411, kastlunger2018}. For extended surfaces, these methods need a countercharge to be placed in the cell to ensure charge neutrality, so that one does not repeat the introduced charge infinitely due to the periodicity. Therefore, the countercharge is set in the implicit electrolyte, as for VASPsol and VASPsol++ \cite{mathew2014implicit,mathew2019implicit, vaspsolpp}, the CANDLE and nonlinear models in JDFTx \cite{sundararaman2017jdftx,10.1063/1.4907731}; or in the jellium above the atoms, as in the solvated jellium method (SJM) \cite{kastlunger2018}. Alternatively, the countercharge is placed in an explicit counter electrode \cite{ surendralal2018first, surendralal2021impact} or imposed through electrostatic boundary conditions, e.g.\ in CP2K \cite{10.1063/1.4940796}. Such grand-canonical static calculations have been used to resolve the potential dependence of adsorption and reaction energetics \cite{patel2025improved, 10.1021/acscatal.3c04224, hossain2020reaction}. 

Nonetheless, static grand-canonical calculations describe optimized interfacial configurations and therefore make it hard to describe the solvent molecules at the interface and the environmental response of the double layer to the applied potential. For capturing these characteristics, a dynamic description is required; this is given by ab initio molecular dynamics (AIMD) simulations at controlled potential. 

As previously stated, the SJM \cite{kastlunger2018} keeps the electrode potential at a target value by adjusting the number of excess electrons, compensated by a jellium countercharge in an implicit-solvent region; however, it does not provide a dynamic description. The fluctuation--dissipation theorem (FDT) of Dei{\ss}enbeck \textit{et al.} \cite{deissenbeck2021,deissenbeck2023} goes one step further: the electrode charge is propagated as an Ornstein--Uhlenbeck process, whose dissipation and fluctuations are linked by the FDT, so that both the charge and the potential fluctuate around a fixed value to form a Gaussian distribution, with the potential building up the latter curve around the target potential. Sechi \textit{et al.} recently combined FDT with SJM in GPAW and applied it to Au(111) in water and alkaline ions \cite{sechi2025}, naming this method FDT-SJM. The cost of such simulations is the main limitation: with a \SI{0.5}{fs} time step, those runs reach about \SI{10}{ps} per potential; this is short compared with the ionic movement at the interface, which ranges from pico- to nanoscales \cite{PhysRevE.70.021506, doi:10.1126/science.adu5781}. 

In the last decade, machine-learning interatomic potentials (MLIPs) have been used to reach longer time scales, beyond tens of ps, and large system sizes~\cite{Behler2007,Bartok2015GaussianIntroduction}. The first generations of MLIPs showed that, once properly trained, they could accurately predict properties of bulk materials \cite{Behler2007,bartok_gaussian_2010,turk_reconstructions_2025,deringer_machine_2017,de_kam_modeling_2026}. However, none of these models could include the effect of external fields.
New models represent the dependence on the electrode charge or the applied field, for example by predicting the Fermi level or the excess charge \cite{wang2025}, by learning the work function and the Born effective charges as the response to a bias charge \cite{bergmann_machine_2025}, by adding a representation of the dielectric response \cite{zhu2025} or of the field response of the electron density \cite{rossi_learning_2025}, by finite-field models \cite{feng2025,brezina_electrochemical_2026}, by long-range electrostatics under an applied bias \cite{wang_ion-modulated_2026}, or by transfer learning across potentials \cite{bianchi2026}. The inclusion of machine-learned dipole models also enables nuclear dynamics driven by external electric fields \cite{stocco_electric-field_2025}. These models reach nanoseconds, but they need system-specific training data at every relevant charge state, and the training data themselves require care \cite{bergmann2026}. Overviews of these and other approaches to include the applied potential in MLIPs are given in recent works by Aouichaoui \textit{et al.} \cite{aouichaoui2026} and by Sulpizi and Behler \cite{sulpizi_atomistic_2027}.

In this work, we present a novel approach that keeps DFT in the loop and reduces the number of DFT calls, coupling multiple time stepping (MTS) with MLIPs, with an analogous procedure to other works that used these approaches for simulations at zero field \cite{mouvet2025}. Multiple time stepping \cite{tuckerman1992} splits the force into a fast, cheap part integrated with a short time step and a slow, expensive correction applied with a longer outer step. In AIMD, the difficulty has been to find an inexpensive fast force that is close enough to that of the ab initio. For this, smaller basis sets \cite{anglada2003}, lower levels of theory \cite{steele2013,kapil2016}, or fragment and range-separated decompositions \cite{luehr2014,liberatore2018} have previously been explored. Machine-learned models trained on specific systems have also been used as the cheap reference \cite{livoth2022,mouvet2025}, and in purely ML dynamics, distilled short-range networks serve as the fast force of a foundation model \cite{cattin2026,gouraud2026}. The outer step is ultimately limited by resonances with the fastest vibrations, which colored-noise thermostats can damp without perturbing the slow dynamics \cite{morrone2011,ceriotti2009,ceriotti2010}.

\begin{figure}[t]
\centering
\includegraphics[width=0.8\textwidth, trim=0cm 0cm 0cm 0cm, clip]{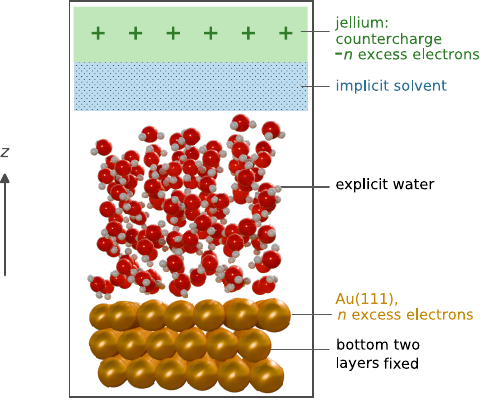}
\caption{Simulated system: Au(111)/water interface in the solvated jellium method (SJM). An Au(111) slab (bottom two layers fixed) carries $n$ excess electrons and is in contact with 36 explicit water molecules per supercell; above the explicit water, an implicit solvent region contains the jellium that carries the countercharge $+n\,e$.}
\label{fig:system}
\end{figure}

Universal MLIPs such as PET-MAD \cite{petmad2025} and MACE-MP-0 \cite{macemp0} allow for a new approach. They describe the short-range covalent and hydrogen-bond forces of water on metals reasonably well without any retraining or finetuning, but they do not account for the electrode charge, the jellium counter charge, nor the implicit solvent.
In terms of the MTS scheme, this is not an issue as long as the missing physics varies slowly: the DFT correction applied at every outer step $\Dt$ then restores the potential-dependent forces, while the MLIP handles the fast O--H vibrations. Here, we show this for the case of Au(111)/water (Figure~\ref{fig:system}, and we describe how the FDT charge update and the energy bookkeeping must be handled when the slow force carries the potential and the charge. To our knowledge, MTS has not previously been applied to constant-potential nor fluctuating-charge AIMD, and universal MLIPs have not been used untrained as the fast force of an AIMD MTS scheme.

The paper is organised as follows. Section~\ref{sec:methods} describes FDT-SJM, the MTS integrator with the charge update on the outer step, the energy-balance diagnostic and the computational details. Section~\ref{sec:results} reports the cost, the integration quality, the potential and charge statistics, the interfacial structure. Section~\ref{sec:results} discusses also why a field-blind fast force is sufficient in our cases.

\section{Methods}\label{sec:methods}
In the following section, we first describe the theory behind the FDT-SJM, the computational approach for keeping the interface simulation at a defined potential, and then we introduce the MTS with a field-blind fast force field. Finally, we present the computational details used for the simulations and the MTS integration. 
\subsection{The FDT-SJM method}
The FDT-SJM is implemented in the electronic-structure software GPAW\cite{gpaw2024, sechi2025}. Its architecture is built on the thermopotentiostat approach \cite{deissenbeck2021}: the system exchanges energy with a fictitious heat bath, and additionally it exchanges charge with a fictitious potentiostat. The fictitious potentiostat has a control mechanism that sets the potential at a value $\Phi_0$, the system's circuit has a resistance $R$, and the instantaneous potential at time $t$ is $\Phi(t)$. By connecting the system to the fictitious potentiostat, a dissipative interaction is created; on the other hand, temperature-dependent fluctuations balance, on average, the energy loss, so that the system stays in equilibrium (fluctuation-dissipation theorem, FDT)\cite{deissenbeck2021,callen1951irreversibility, deissenbeck2023}. This method allows one to perform a simulation of a charged interface while avoiding the introduction of artificially induced dipoles or requiring instantaneous relaxation of the system after reaction\cite{doi:10.26434/chemrxiv.15009242/v1}. 

In order to charge a periodic system, the supercell must be charge-neutral. To achieve this, we use the SJM \cite{kastlunger2018} (Fig.~\ref{fig:system}). In the SJM, the $n$ excess electrons placed on the electrode are compensated by a countercharge of equal absolute value but opposite sign on a jellium, positioned in the region above the explicit solvent.
The charge on the atoms region and the countercharge in the vacuum region induce an electric field in the supercell, which is screened by an implicit solvent cavity constructed with the method by Held and Walther \cite{held2014}.

Finally, the electrostatic problem is solved with a modified generalized Poisson equation.
The FDT-SJM introduces an equation of motion for the system's charge $n$: 
\begin{align}
    n(t+\delta t) &= n(t) - \underbrace{ C_0 [(\Phi(t) - \Phi_0)](1 - \exp{(-\delta t/\tau)})}_{\text{dissipation}} + \underbrace{\eta \sqrt{ k_B T C_0   (1-\exp{(-2\delta t/\tau)})}}_{\text{fluctuation}}, \label{eq:fdt}
\end{align}
where $C_0$ is the capacitance of the electrode in vacuum,  $T$ is the temperature, $k_B$ is the Boltzmann constant, $\Phi_0$ is the target potential for the potentiostat, $\Phi$ is the electrode potential at time t, $\tau = RC_0$ is the relaxation time, and $\eta$ is a Gaussian random number with a mean of 0 and a standard deviation of 1. \\ 

In other words, the FDT-SJM uses the SJM for charging the cell and the FDT for describing the charge as a function of time.

\subsection{Multiple time stepping with a field-blind fast force}

\begin{figure}[t]
\centering
\includegraphics[width=\textwidth]{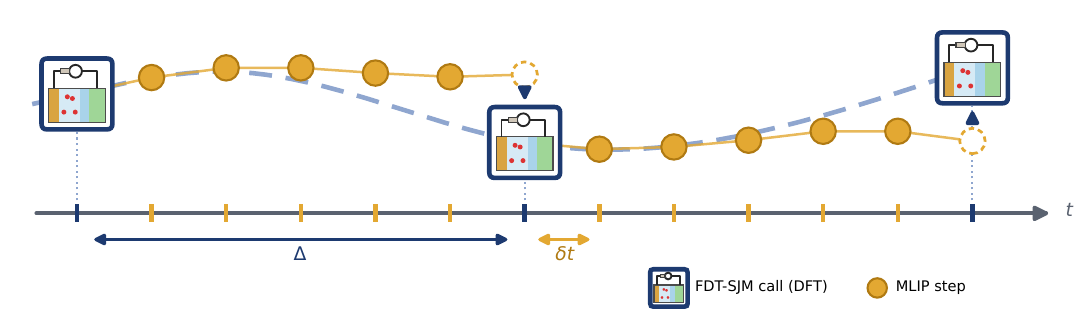}
\caption{Multiple-time-step FDT-SJM. A universal MLIP that is not aware of the electrode charge or potential propagates the nuclei with $\delta t=\SI{0.5}{fs}$ (circles). Every outer step $\Delta$ (squares), a constant-charge FDT-SJM DFT calculation of the cell in Fig.~\ref{fig:system}, connected to a thermopotentiostat at target potential $\Phi_0$ \cite{sechi2025}, provides the slow force $\mathbf{F}_\mathrm{SJM}-\mathbf{F}_\mathrm{MLIP}$, which corrects the trajectory (arrows), and the electrode potential $\Phi_k$. The excess charge is then updated with the FDT equation, Eq.~\eqref{eq:fdt}, with time step $\Delta$. Dashed line: the trajectory that full AIMD would follow.}
\label{fig:scheme}
\end{figure}

The idea is to combine MTS with the following decomposition of the force acting on the atoms:
\begin{equation}
 \mathbf{F}(\mathbf{R},n) = \underbrace{\mathbf{F}_\mathrm{MLIP}(\mathbf{R})}_{\text{fast}} + \underbrace{\left[\mathbf{F}_\mathrm{SJM}(\mathbf{R},n)-\mathbf{F}_\mathrm{MLIP}(\mathbf{R})\right]}_{\text{slow}} ,
\end{equation}
and integrate it with the reversible reference system propagator algorithm (r-RESPA) scheme \cite{tuckerman1992} (Fig.~\ref{fig:scheme}). With $\mathbf{F}_\mathrm{MLIP}(\mathbf{R})$ being the forces of the universal MLIP that are computed at each internal step, $\mathbf{F}_\mathrm{SJM}(\mathbf{R},n)$ being the force of the AIMD of the charged interface, computed only in the outer step. Our scheme is summarized in Algorithm \ref{alg:mts}. In the MTS scheme, there are two different integration steps: the outer step of length $\Dt$ consists of a half kick with the slow force, $M=\Dt/\dt$ velocity-Verlet steps of length $\dt=\SI{0.5}{fs}$ with the MLIP force, and a second half kick with the slow force evaluated at the new positions. The MLIP sees neither $n$ nor $\Phi$, therefore, it is as doing a constant potential simulation (as the algorithm is not aware of the charge, it is not changing it; thus, some might see it as a \textit{constant charge} simulation). One FDT-SJM calculation is performed per outer step $\Dt$, at fixed $n_k$; it provides $\mathbf{F}_\mathrm{SJM}$ and $\Phi_k$, after which $n_{k+1}$ is obtained from Eq.~\eqref{eq:fdt} with time step $\Dt$. The force evaluated with $n_k$ at $\mathbf{R}_k$ serves both as the closing kick of step $k-1$ and the opening kick of step $k$, and $n_{k+1}$ is first used at $\mathbf{R}_{k+1}$. The charge is therefore propagated on the outer time step, consistently with the fact that it only enters the slow force. 

The scheme is implemented with i-PI \cite{ipi3}, with the MLIP evaluated via the metatomic interface~\cite{bigi_metatensor_2026}, combined with a native i-PI potentiostat that we implemented. More information on the technical implementation can be found in the Supplementary Materials (SM).

\begin{algorithm}[t]
\caption{One outer step $k$ of MTS FDT-SJM.}\label{alg:mts}
\begin{algorithmic}[1]
\State Given $\mathbf{R}_k$, $\mathbf{v}$, $n_k$, and $\mathbf{F}_\mathrm{SJM}(\mathbf{R}_k,n_k)$, $\Phi_k$ from the previous call
\State $\mathbf{v}\gets\mathbf{v}+\tfrac{\Dt}{2}\,M^{-1}\mathbf{F}_\mathrm{SJM}(\mathbf{R}_k)$ \Comment{opening slow kick}
\For{$j=1,\dots,\Dt/\dt$} \State velocity-Verlet step with $\mathbf{F}_\mathrm{MLIP}$ and GLE thermostat, time step $\dt$ \EndFor
\State $n_{k+1}\gets$ FDT update, Eq.~\eqref{eq:fdt}, with $\Phi_k$ and time step $\Dt$
\State DFT-SJM at $(\mathbf{R}_{k+1},n_{k+1})$ $\Rightarrow$ $\mathbf{F}_\mathrm{SJM}$, $\Phi_{k+1}$
\State $\mathbf{v}\gets\mathbf{v}+\tfrac{\Dt}{2}\,M^{-1}\mathbf{F}_\mathrm{SJM}(\mathbf{R}_{k+1})$ \Comment{closing slow kick}
\end{algorithmic}
\end{algorithm}

\subsection{Energy-balance diagnostic}\label{sec:cq}

In the theoretical derivation, NVE and NVT conserve, respectively, the total energy and the effective energy; however, numerical integration introduces an error.
To measure the integration error, we identify a conserved quantity, $H$, for our ensemble from the energy returned by the force engine, here $\Omega$, plus the kinetic energy and the heat exchanged with the thermostat. At fixed $n$, however, the SJM forces are gradients of $E=\Omega-n\Phi$, not of $\Omega$, so the quantity conserved by the fixed-charge dynamics is $H-n\Phi$. In the fixed-charge microcanonical runs described below, the fluctuation of $H$ is as large as that of the kinetic energy, $\sigma(H)/\sigma(K)=1.0$--1.1, whereas for $H-n\Phi$ it drops to 0.07--0.10 at $\Dt\le\SI{2}{fs}$.

The FDT-SJM update changes $n$ at fixed nuclear positions and injects the energy
\begin{equation}
 \delta E_k = E(\mathbf{R}_k,n_k+\Delta n_k) - E(\mathbf{R}_k,n_k) \simeq -\left(\Phi_k\,\Delta n_k + \tfrac12 s\,\Delta n_k^2\right),
\end{equation}
where we used $\partial E/\partial n = -\Phi$ and $s=\partial\Phi/\partial n$. This relation follows from $\partial\Omega/\partial n = n\,\partial\Phi/\partial n$, which we verified by finite differences with GPAW SJM at fixed geometry to within \SIrange{3}{4}{\percent} error, see Supplementary Materials (SM), Table~S3. We therefore monitor the energy-balance diagnostic
\begin{equation}
 H'_k = H_k - n_k\Phi_k - \sum_{j<k}\delta E_j ,
 \label{eq:hprime}
\end{equation}
which contains no fitted parameter; $s$ enters only the second-order term. $H'$ is the conserved quantity of the thermostatted dynamics with charge updates, so any drift is a numerical error. This error has three different sources: (i) the finite time step, (ii) the second-order expansion of $\delta E_k$ with an approximate slope $s$, and (iii) the residual SCF error, including any inconsistency between the SJM energies and forces. Only (i) is the integration error that we want to measure. Since (ii) and (iii) are also present in the \SI{0.5}{fs} reference, we attribute to the integration only the part of the drift that exceeds the drift of that reference (Section~\ref{sec:integration}). Over \SI{5}{ps}, the sum of the $\delta E_j$ amounts to \SIrange{5.7}{6.9}{eV} at \num{-0.84} to \SI{0.76}{V}; this is the energy injected by the FDT noise and balanced on average by its dissipative part. 
We quantify the integration quality by two quantities. The first is the drift of $H'$, expressed in $k_\mathrm{B}T$ per degree of freedom (DOF) per ps, which measures the systematic error that accumulates over time. The second is the ratio $\sigma(H')/\sigma(K)$ between the fluctuation of $H'$ and that of the kinetic energy $K$, which measures the noise of the integration \cite{van_gunsteren_algorithms_1977,watanabe_dynamics_1993}. Because the fluctuation of $K$ is set only by the temperature and the number of degrees of freedom, this ratio compares the integration error with the natural thermal fluctuations of the system, independently of its size: it vanishes for an exact integrator and approaches 1 when the error is as large as the kinetic-energy fluctuations themselves.

\subsection{Computational details}

The simulations follow the parameters used for the simulations by Sechi \textit{et al.} \cite{sechi2025}.
In particular, we apply our method to the test case of the system of Au(111)/water interface of Ref.~\cite{sechi2025}: a $3\times3\times3$ Au slab with 36 water molecules (Fig.~\ref{fig:system}), that is 135 atoms in a cell of $8.655\times8.655\times\SI{37.711}{\angstrom^3}$, periodic in $x$ and $y$ and with the two bottom layers of Au fixed. DFT calculations use GPAW \cite{gpaw2024} in LCAO mode \cite{larsen2009} with the dzp basis, the PBE functional \cite{pbe1996}, $2\times2\times1$ $k$-points, a grid spacing of \SI{0.2}{\angstrom} and the SJM implicit solvent \cite{kastlunger2018,held2014} (cavity from the water layer, $\varepsilon_\infty=78.36$, surface tension \SI{18.4}{mN\,m^{-1}}). The fast forces come from PET-MAD v1.0.2 \cite{petmad2025} evaluated on CPU, in the SI there are also tests with MACE-MP-0 (medium) \cite{macemp0} .

Regarding the reference simulations, we analyzed the AIMD trajectories of Ref~\cite{sechi2025} with a timestep of 0.5~fs, with an external target electrode potential in the range between -0.84 and 0.76 V vs SHE. MTS runs start from the last frame of the corresponding reference trajectory from Ref.~\cite{sechi2025}, with $\Dt=2$, 3, 4 and \SI{5}{fs}, and the trajectories last \SI{5}{ps}. At $\Dt=\SI{3}{fs}$, two further independent runs per potential start from the first and the middle frame of the reference with new thermal velocities and new random seeds.

\paragraph{Structural analysis} To validate our MTS-results we will compare some physical observable computed via MTS and full AIMD. Densities $\rho_\mathrm{O}(z)$ are measured from the topmost Au atom. The dipole orientation angle $\gamma$ is the angle between the water dipole moment and the surface normal for water molecules with the O-atom within \SI{5}{\angstrom} of the surface ($\gamma=0^\circ$: H pointing away from the metal). O--O distances use an exact two-dimensional minimum image, and all lateral periodic images within \SI{6}{\angstrom} are counted. Because the water film is finite and layered, we do not normalise the pair histogram by spherical shells. Instead, $g_\mathrm{OO}(r)$ is the pair histogram divided by that of an ideal reference with the same O heights in every frame but random lateral positions, so that $g_\mathrm{OO}\to1$ denotes the absence of lateral correlation at fixed density profile.

\section{Results and discussions}\label{sec:results}
We first establish how much MTS gains and whether it reproduces the mean electrode charge (Section~\ref{sec:cost}), then how well it integrates the equations of motion (Section~\ref{sec:integration}). Independent runs then separate statistical from systematic differences in the charge (Section~\ref{sec:stats}) and in the interfacial water structure (Section~\ref{sec:water-structure}). Finally, we identify what limits the outer time step and how this limit can be moved (Section~\ref{sec:limit}).

\subsection{Speed-up and mean charge}\label{sec:cost}

\begin{figure}[t]
\centering
\includegraphics[width=\textwidth]{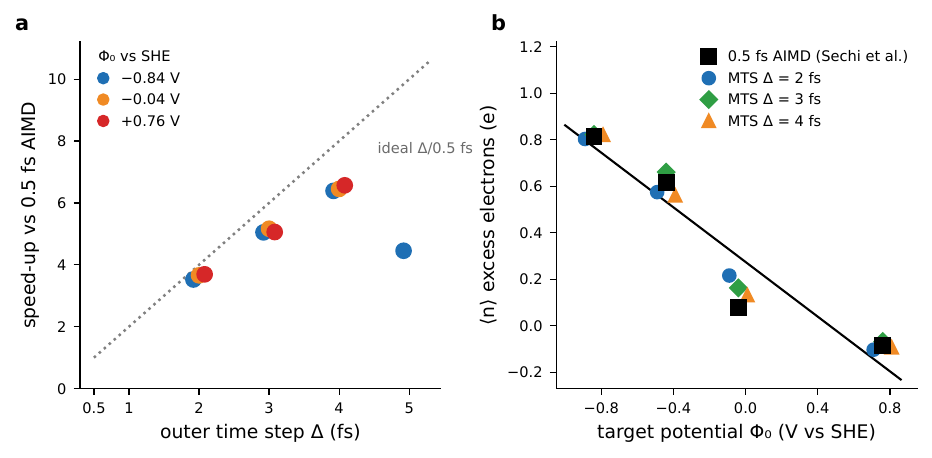}
\caption{Outer-time-step scan with PET-MAD.
(a) Speed-up over \SI{0.5}{fs} AIMD in the same i-PI/GPAW setup (\SI{40.9}{s} per step) against the outer step $\Dt$, at $-0.84$, $-0.04$ and \SI{0.76}{V} vs SHE; the dotted line is the ideal speed-up $\Dt/\SI{0.5}{fs}$. The speed-up falls below ideal because the SCF needs more iterations as $\Dt$ grows.
(b) Mean excess charge $\langle n\rangle$ against the target potential for MTS at $\Dt=2$, 3 and \SI{4}{fs} (points offset in $\Phi_0$ for clarity), compared with the \SI{0.5}{fs} AIMD of Ref.~\cite{sechi2025} (squares) and a linear fit to it.}
\label{fig:scan}
\end{figure}

The pure AIMD costs \SI{40.9}{s} per step on two LUMI-C nodes, each with two 64-core AMD EPYC 7763 processors (2.45 GHz) and 256 GiB of memory, with the i-PI/GPAW setup described earlier. The MLIP adds less than \SI{1}{s} per outer step, so an outer step costs one DFT call. This cost grows slowly with $\Dt$ because the SCF starts from the density of a geometry further away from the previously computed: 44.3--46.7, 46.9--49.9 and \SIrange{49.8}{52.1}{s} per outer step at $\Dt=2$, 3 and \SI{4}{fs} (\num{-0.84} to \SI{0.76}{V}). The resulting speed-ups are 3.5--3.7, 4.9--5.2 and 6.3--6.6 with MLIP, 10--20\,\% below the ideal $\Dt/\SI{0.5}{fs}$ (Fig.~\ref{fig:scan}a). A \SI{5}{ps} trajectory takes about \SI{114}{h} as AIMD, \SI{22.5}{h} at $\Dt=\SI{3}{fs}$ and \SI{18}{h} at $\Dt=\SI{4}{fs}$. At $\Dt=\SI{5}{fs}$ the dynamics heats up (Section~\ref{sec:integration}), the SCF needs two to three times more iterations, and the speed-up falls to 4.5.

The number of SCF iterations per call rises from 14.5 at \SI{0.5}{fs} to 20.1 at \SI{4}{fs} (SM, Fig.~S4). It is the same with and without the FDT charge update at the same $\Dt$ (16.0 vs 15.9, 17.8 vs 17.4 and 20.1 vs 20.1 at 2, 3 and \SI{4}{fs}) and is uncorrelated with the size of the charge step (rms \SIrange{0.019}{0.026}{e}), so the SCF cost is set by the atomic displacement between calls, not by the charge change. GPAW's default starting guess in LCAO mode, the previous density matrix with the basis functions at the new positions, could not be improved by extrapolating the SCF correction from previous calls (SM, Section~S5).

The MLIP sees neither the charge nor the potential, so the dependence of the electrode charge on $\Phi_0$ must come entirely from the outer correction. Figure~\ref{fig:scan}b shows that it does: for every $\Dt\le\SI{4}{fs}$, the mean excess charge agrees with the AIMD reference within \SI{0.06}{e} at $-0.84$, $-0.44$ and \SI{0.76}{V} and follows its non-linear shape, steep between $-0.84$ and \SI{-0.04}{V} and flat between $-0.04$ and \SI{0.76}{V}. At \SI{-0.04}{V} the single runs lie 0.05--\SI{0.14}{e} above the reference, with no trend in $\Dt$. Section~\ref{sec:stats} shows that this offset is within the run-to-run spread at that potential.

\subsection{Integration quality}\label{sec:integration}

\begin{figure}[t]
\centering
\includegraphics[width=\textwidth]{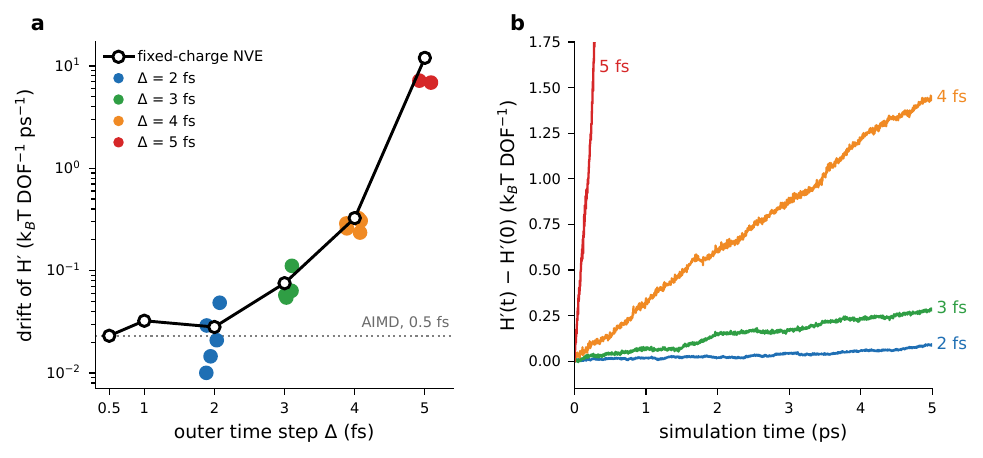}
\caption{Integration diagnostics. (a) Drift of the energy-balance diagnostic $H'$ (Eq.~\ref{eq:hprime}) against the outer time step: fixed-charge NVE runs at \SI{-0.84}{V} (open circles, line) and GLE + FDT production runs, both MLIPs and all potentials (filled circles, coloured by $\Dt$); dotted line: \SI{0.5}{fs} AIMD. (b) $H'(t)-H'(0)$ per DOF for the \SI{-0.84}{V} PET-MAD production runs at $\Dt=2$--\SI{5}{fs}. }
\label{fig:integration}
\end{figure}

Figure~\ref{fig:integration} and Table~\ref{tab:criterion} summarise the integration error. The open circles in Fig.~\ref{fig:integration}a represent the $H-n\Phi$ drifts without thermostat and at fixed charge for different values of the outer step. With GLE + FDT and $H'$ from Eq.~\eqref{eq:hprime}, the production runs drift by the same amount as the NVE runs at every $\Dt$, for both MLIPs and all potentials (Fig.~\ref{fig:integration}a, filled circles): 0.010--0.049 at \SI{2}{fs}, 0.055--0.111 at \SI{3}{fs} and 0.24--0.33 at \SI{4}{fs}. The same agreement holds for the fluctuation ratio $\sigma(H')/\sigma(K)$ in \SI{0.5}{ps} blocks (Table~\ref{tab:criterion}). The drift is therefore set by the integration of the nuclear dynamics; once its energy is accounted for, the stochastic charge update adds no drift detectable above that of the fixed-charge runs. Fig.~\ref{fig:integration}b shows instead the drift in H' accumulated along a production trajectory over \SI{5}{ps}: at $\Dt
= 5$~fs the simulation itself is not stable where temperature reaching \SI{1200}{K}, while for the other values of $\Dt$ the simulations are stable but the drift increases with $\Dt$.

The residual drift of the \SI{0.5}{fs} AIMD itself, \SI{2}{meV} per atom per ps, does not come from the SCF tolerance: tightening the energy, density and eigenstate criteria to $10^{-6}$\,eV/electron, $10^{-6}$ and $4\times10^{-10}$ changes it from 0.023 to \num{0.029} $k_\mathrm{B}T$/DOF/ps (see SM, Table~S2).

\begin{table}[t]
\centering
\caption{Acceptance criterion for the outer time step (\num{-0.84} to \SI{0.76}{V}). Drifts in $k_\mathrm{B}T$/DOF/ps; $\sigma(H')/\sigma(K)$ in \SI{0.5}{ps} blocks. Speed-up relative to \SI{0.5}{fs} AIMD in the same setup.}
\label{tab:criterion}
\resizebox{\textwidth}{!}{%
\begin{tabular}{rllllll}
\toprule
$\Dt$ (fs) & NVE drift & production drift & NVE $\sigma(H')/\sigma(K)$ & production $\sigma(H')/\sigma(K)$ & speed-up & comment \\
\midrule
0.5 & 0.023 & -- & 0.08 & -- & 1 & reference \\
2 & 0.028 & 0.010--0.049 & 0.10 & 0.08--0.12 & 3.5--3.7 & as AIMD \\
3 & 0.075 & 0.055--0.111 & 0.15 & 0.16--0.17 & 4.9--5.2 & as AIMD (recommended) \\
4 & 0.33 & 0.24--0.33 & 0.28 & 0.33--0.40 & 6.3--6.6 & static averages only \\
5 & 12 & 6.9--7.2 & 0.42 & 2.4--2.6 & 3.9--4.5 & unstable \\
\bottomrule
\end{tabular}}
\end{table}

We accept a value of $\Dt$ for production when (i) the NVE drift is at most four times that of AIMD and $\sigma(H')/\sigma(K)\le0.2$, (ii) the production drift is below \num{0.1} $k_\mathrm{B}T$/DOF/ps, i.e.\ it takes longer than \SI{10}{ps} to accumulate $k_\mathrm{B}T$ per DOF, (iii) all species are at the target temperature, and (iv) $\sigma_\Phi$, $\langle n\rangle$ and $\sigma_n$ agree with AIMD. $\Dt=2,\SI{3}{fs}$ is indistinguishable from AIMD. $\Dt=\SI{4}{fs}$ gives correct static averages, but the thermostat has to remove \SIrange{2}{3}{eV\,ps^{-1}} of error heat. $\Dt=\SI{5}{fs}$ is unstable, more details on the applicability limits in Section~\ref{sec:limit}.

\subsection{Capacitance, Potential and charge fluctuations}\label{sec:stats}

\begin{figure}[t]
\centering
\includegraphics[width=0.8\textwidth]{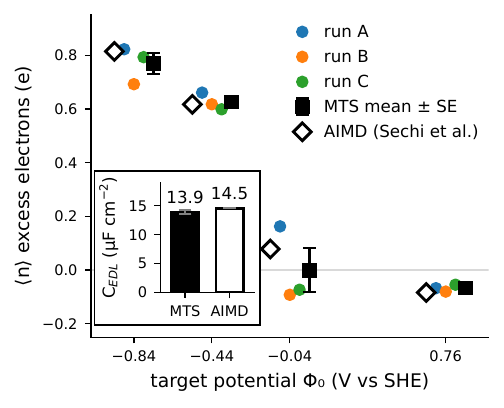}
\caption{Three independent runs per potential at $\Dt=\SI{3}{fs}$ (PET-MAD, \SI{5}{ps} each). Mean excess charge of each run (A, started from the same frame as the runs of Fig.~\ref{fig:scan}; B and C, from other frames of the reference trajectory), their mean $\pm$ standard error, and the \SI{0.5}{fs} AIMD of Ref.~\cite{sechi2025}. Inset: double-layer capacitance from the linear fit of $\langle n\rangle$ against $\Phi_0$ (\num{-0.84} to \SI{0.76}{V}); MTS, mean $\pm$ standard error over the three sets of runs, $13.9\pm0.3$\,\si{\micro F\,cm^{-2}}; AIMD, \SI{14.5}{\micro F\,cm^{-2}}.}
\label{fig:replicas}
\end{figure}

\begin{table}[t]
\centering
\caption{Statistics of three independent \SI{5}{ps} runs per potential at $\Dt=\SI{3}{fs}$ (PET-MAD; mean $\pm$ standard error), compared with the \SI{0.5}{fs} AIMD of Ref.~\cite{sechi2025}.}
\label{tab:replicas}
\resizebox{\textwidth}{!}{\begin{tabular}{rrrrrrr}
\toprule
$\Phi_0$ (V vs SHE) & $\langle n\rangle$ MTS (e) & $\langle n\rangle$ AIMD (e) & $\langle\Phi\rangle$ MTS (V) & $\sigma_\Phi$ MTS (V) & $\sigma_\Phi$ AIMD (V)  \\
\midrule
-0.84 & $+0.769\pm0.039$ & +0.814 & $3.57\pm0.05$ & $0.626\pm0.011$ & 0.612 \\
-0.44 & $+0.626\pm0.018$ & +0.617 & $4.05\pm0.01$ & $0.63\pm0.03$ & 0.651 \\
-0.04 & $-0.001\pm0.082$ & +0.100 & $4.46\pm0.07$ & $0.589\pm0.006$ & 0.606 \\
0.76 & $-0.067\pm0.007$ & -0.084 & $5.23\pm0.02$ & $0.599\pm0.015$ & 0.622 \\
\bottomrule
\end{tabular}}
\end{table}

The electrode charge relaxes in tens of femtoseconds, but its mean is coupled to the reorganisation of the interfacial water, which is at these simulation conditions is at least two orders of magnitude slower \cite{doi:10.1126/science.adu5781}.  A single \SI{5}{ps} run therefore does not fix $\langle n\rangle$ to better than a few hundredths of an electron, and the block error estimated within one run underestimates the true uncertainty. To measure the run-to-run spread directly, we ran three independent runs (A--C) per potential at $\Dt=\SI{3}{fs}$ (Fig.~\ref{fig:replicas}, Table~\ref{tab:replicas}). At $-0.84$, $-0.44$ and \SI{0.76}{V}, the mean values between the runs , $0.77\pm0.04$, $0.63\pm0.02$ and $-0.067\pm\SI{0.007}{e}$, lie within \SI{0.05}{e} of the AIMD values (0.81, 0.62 and \SI{-0.08}{e}). 

The double-layer capacitance from the slope of $\langle n\rangle$ against $\Phi_0$ is $13.9\pm0.3$\,\si{\micro F\,cm^{-2}} (mean and standard error over the three sets of runs; 14.4, 13.3 and 14.0 individually), against \SI{14.5}{\micro F\,cm^{-2}} from the AIMD at the same potentials (Fig.~\ref{fig:replicas}, inset). Since $\langle n\rangle(\Phi_0)$ for the analyzed potentials is not linear, the linear-fit capacitance is a summary number only.

The potential fluctuations are reproduced as well. Then $\sigma_\Phi$ is \SIrange{0.55}{0.67}{V} for every $\Dt\le\SI{4}{fs}$ at \num{-0.84} to \SI{0.76}{V}, against \SIrange{0.61}{0.65}{V} in the reference, and does not depend on $\Dt$.

\begin{figure}[t]
\centering
\includegraphics[width=0.99\textwidth]{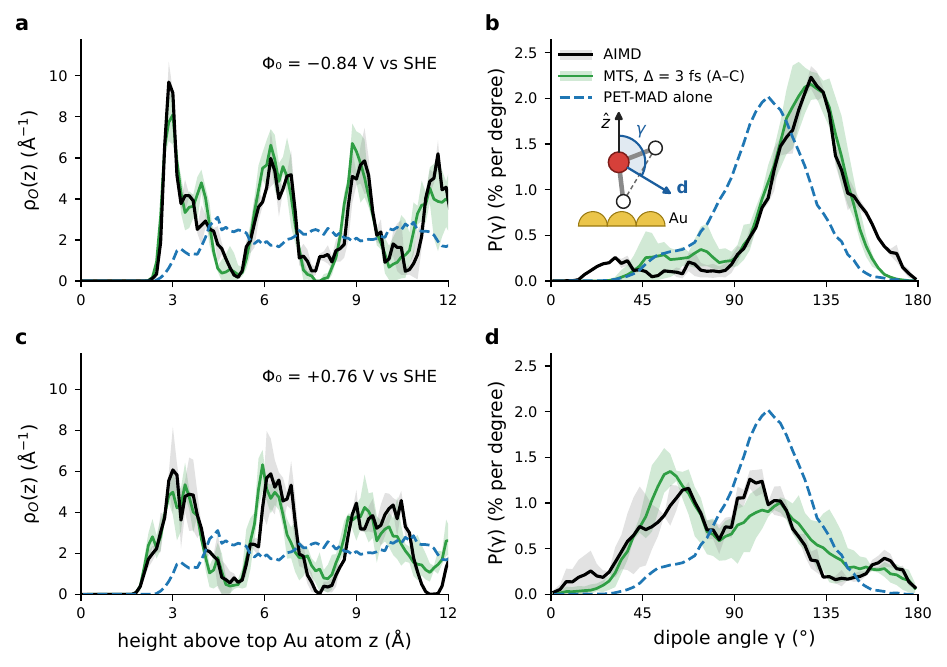}
\caption{Interfacial water structure at \SI{-0.84}{V} (upper panels) and \SI{0.76}{V} (lower panels). (a,c) O density as a function of the height above the topmost Au atom. (b,d) Distribution of the angle $\gamma$ between the water bisector and the surface normal for molecules within \SI{5}{\angstrom} of the surface ($\gamma=180^\circ$: H pointing to the metal). AIMD in black where a grey band shows the averages over its first and second halves. MTS at $\Dt=\SI{3}{fs}$ in green, pooled over three independent runs (A--C, Fig.~\ref{fig:replicas}). The blue dashed line represent the results from a \SI{45}{ps} of PET-MAD alone, without field, jellium or implicit solvent (the same curve in both rows). The inset of panel b shows a schematic representation of angle $\gamma$. }
\label{fig:structure}
\end{figure}

\subsection{Water structure}\label{sec:water-structure}

Figure~\ref{fig:structure} compares the water structure of MTS at $\Dt=\SI{3}{fs}$ with the same-setup AIMD at the two ends of the potential range, $-0.84$ and \SI{0.76}{V}. 
The orientation distribution of 8--9 contact-layer molecules sampled over \SI{4.5}{ps} is noisy due to the finite number of waters; therefore, we refer to the peak and its distribution in the following analysis. As shown in Fig.~\ref{fig:structure}, the MTS simulations manage to get the correct dipole angle distribution $P(\gamma)$ from AIMD within its spread. Differences between $P(\gamma)$ at different $\Dt$ are of the same size as those between independent runs at the same $\Dt$. The O--O pair correlation and the first-shell coordination agree likewise.
The density profiles have the same layering: a contact layer at \SIrange{2.9}{3.0}{\angstrom} above the topmost Au atom \cite{10.1021/acs.jpcc.0c11089}, followed by layers near 6 and \SI{9}{\angstrom} (Fig.~\ref{fig:structure}a,c). The potential reorients the contact layer, because the two potentials are separated by the potential of zero charge. The potential of zero charge for Au(111) with this level of theory was calculated to be 0.63 $\pm$ 0.15 V vs SHE \cite{sechi2025}. At \SI{-0.84}{V}, the dipole angle distribution is peaked at large $\gamma$, $\langle\gamma\rangle=121.0^\circ$,  indicating H pointing towards the metal (H-down structure) in AIMD \cite{li2019situ}. At \SI{0.76}{V} the $\gamma$ dipole angle distribution in broad (Fig.~\ref{fig:structure}b,d). In particular, the distribution peaks at two points, one at $60^\circ$ and the second at $110^\circ$. The peak at $60^\circ$ signifies that the waters are reorienting into an O-down structure \cite{10.1039/d1sc00354b, doi:10.1126/sciadv.abb1219} and thus  that the  MTS reproduces this expected water reorientation.

\paragraph{Unassisted PET-MAD simulations.} To show the extent of the field-dependent DFT correction contribution, Fig.~\ref{fig:structure} also shows \SI{45}{ps} of a trajectory run with the PET-MAD alone (dashed line). Without the correction, the contact layer is lost: the first O peak moves from \SI{2.9}{\angstrom} to \SI{4.5}{\angstrom}, the number of O within \SI{4.5}{\angstrom} of the surface drops from 8.9 in the AIMD reference and 8.1--8.5 in MTS to 3.1, and the layering of $\rho_\mathrm{O}(z)$ disappears. The orientation, $\langle\gamma\rangle=104^\circ$, is necessarily the same at both potentials, because the MLIP sees no field, whereas AIMD and MTS reorient by $34^\circ$ between $-0.84$ and \SI{0.76}{V}. The total water dipole $P_z$ is \SI{-0.9}{e\,\angstrom}, against \SI{-8.5}{e\,\angstrom} in the same-setup AIMD and \SI{-8.4}{e\,\angstrom} in MTS at \SI{-0.84}{V}. The MLIP-only run lacks the field, the jellium and the implicit solvent, so it is not a model of the charged interface. It shows that the interfacial structure of the MTS runs is imposed by the FDT-SJM correction applied every outer step, even though the MLIP integrates five of every six steps.

\subsection{Limiting factors of the outer time step}\label{sec:limit}

\begin{figure}[t]
\centering
\includegraphics[width=0.99\textwidth]{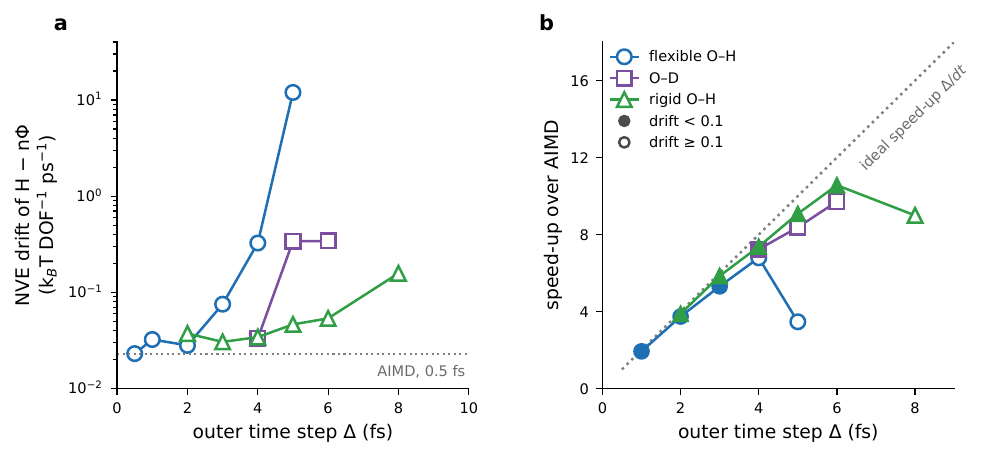}
\caption{Largest usable outer time step. Fixed-charge NVE runs of \SI{0.5}{ps} at \SI{-0.84}{V}, with PET-MAD inner steps of \SI{0.5}{fs} and a DFT correction every $\Dt$, for flexible water (circles), deuterated water (squares) and water with rigid O--H bonds (triangles). (a) Drift of $H-n\Phi$, in $k_\mathrm{B}T$ per degree of freedom per ps, against $\Dt$. The dotted line is the run with $\Dt=\SI{0.5}{fs}$, i.e.\ DFT at every step. (b) Speed-up over AIMD, in wall time per simulated time. The dotted line is the ideal $\Dt/\SI{0.5}{fs}$. Filled markers represent drift below $0.1\,k_\mathrm{B}T$ per DOF per ps, on the other hand open markers represent drift at or above it.}
\label{fig:limit}
\end{figure}

Why does the integration fail at $\Dt=\SI{5}{fs}$, and can a larger outer step be reached? The slow force correction due to the effect of the external field $\mathbf{F}_\mathrm{SJM}-\mathbf{F}_\mathrm{MLIP}$ is quite large but mostly static or slowly varying. Projected onto the internal coordinates of each water molecule, its fluctuating part is 55\,\% rigid-body motion, 39\,\% O--H stretch and 5\,\% bend; above \SI{1200}{cm^{-1}}, however, 88\,\% of its magnitude lies in the O--H stretch (SM, Section~S9). Along the bond, the correction acts as a spring: the O--H bond of PET-MAD is softer than that of DFT, and the slow force restores 8.4\,\% of the DFT stretch stiffness (8.8\,\% for MACE-MP-0). In impulse MTS this spring is applied as a kick once every $\Dt$, and a harmonic mode driven in this way becomes unstable when $\Dt$ approaches half its period, because the kicks then arrive in phase with the vibration \cite{biesiadecki1993,ma2003}. With the spread of O--H periods in the MLIP dynamics ( \SIrange{10.3}{12.3}{fs}), 5\,\% of the bonds are unstable at $\Dt=\SI{4.6}{fs}$ (SM, Section~S9). The same model predicts the onset at \SI{6.4}{fs} for deuterated water, and at \SI{9.5}{fs} for rigid O--H bonds, where the bend (period \SI{20.7}{fs}) becomes the fastest intramolecular mode.

We tested this idea by removing the fastest mode in these two ways, at fixed charge and otherwise identical settings (Fig.~\ref{fig:limit}a). Flexible water stays at the AIMD level up to \SI{2}{fs}, rises at 3 and \SI{4}{fs} (0.075 and 0.33 $k_\mathrm{B}T$/DOF/ps) and diverges at \SI{5}{fs}. Deuterated water is at the AIMD level at \SI{4}{fs} (0.033 $k_\mathrm{B}T$/DOF/ps) and rises to 0.34 $k_\mathrm{B}T$/DOF/ps at 5 and \SI{6}{fs}. With rigid O--H bonds, the drift stays at 0.031--0.054 $k_\mathrm{B}T$/DOF/ps up to \SI{6}{fs} and reaches 0.16 at \SI{8}{fs}. The limit thus moves with the period of the fastest mode, as predicted. 

Removing the fastest mode translates directly into speed (Fig.~\ref{fig:limit}b). With a drift below $0.1\,k_\mathrm{B}T$/DOF/ps, flexible water reaches a speed-up of 5.3 at \SI{3}{fs}, deuterated water 7.2 at \SI{4}{fs}, and rigid O--H water 10.6 at \SI{6}{fs}, close to the ideal value because the cost per DFT call grows only from 41 to \SI{46}{s}; at \SI{8}{fs} the simulations becomes unstable and the cost rises to \SI{73}{s} and the speed-up falls to 9.0. 
Rigid O--H bonds are, however, a different water model, and the behaviour of water is known to depend on it \cite{allesch_first_2004,leung_ab_2006,guymon_effects_2003}. Section~S11 in the SM shows the effects of the rigid model on the water distribution in our simulation. 

\paragraph{Sufficiency of a field-blind force} Along the \SI{-0.84}{V} reference trajectory, the difference between SJM and MLIP forces has a root-mean-square error (RMSE) of \SI{0.34}{eV\,\angstrom^{-1}} for PET-MAD and \SI{0.36}{eV\,\angstrom^{-1}} for MACE-MP-0, against an RMSE DFT force of \SI{0.63}{eV\,\angstrom^{-1}}. This is a large error for an MLIP, but it is mostly static or slowly varying: about \SI{0.32}{eV\,\angstrom^{-1}} is static, \SI{0.12}{eV\,\angstrom^{-1}} fluctuates, and only \SIrange{0.04}{0.06}{eV\,\angstrom^{-1}} lies above \SI{1200}{cm^{-1}}, in the range of the water bend and stretch (SM, Section~S9). The field, the jellium and the implicit solvent act on the slow, collective coordinates of the interfacial water, the rigid-body motion that carries most of the fluctuating correction, and the outer correction captures them; the MLIP-only control (Fig.~\ref{fig:structure}) shows how large this contribution is. The MLIP only needs to describe the fast intramolecular and hydrogen-bond motion, which universal potentials learn from bulk and molecular data. Because neither MLIP was trained on charged interfaces, the same model serves every potential, and new interfaces require no training data.

\section{Conclusions}

Multiple time stepping with an untrained, field-blind universal MLIP as the fast force accelerates constant-potential FDT-SJM AIMD of Au(111)/water five-fold at an outer step of \SI{3}{fs}, and six-fold at \SI{4}{fs} for static averages. The MLIP never sees the electrode charge or potential, yet the mean charge follows the AIMD reference across \num{-0.84} to \SI{0.76}{V}, and three independent runs per potential give a double-layer capacitance compatible with AIMD. We also compared physical observables with their counterpart from AIMD to show that our methods reproduced the results. The density and orientation of interfacial water, including the potential-driven reorientation of the contact layer, agree with AIMD run in the same setup within the spread of independent runs. We proved that using the MLIP alone cannot reproduce the behaviour of the double layer. Thus, the interfacial structure is imposed by the FDT-SJM correction applied at every outer step. We also showed how to monitor the integration error with an energy-balance diagnostic that accounts for the constant-charge forces and for the energy of the charge updates. The outer step is limited by resonance of the O--H stretch with the impulsive correction, which a linear model predicts from the stiffness error of the MLIP and the bond period. Substituting hydrogen with deuterium or fixing the O-H bonds moves this limit and gives up to ten-fold speed-ups. Because no training is involved, the multiple time stepping approach transfers directly to other electrode/electrolyte combinations and to more expensive electronic-structure methods.

\section*{Data and code availability}
The i-PI client, the FDT driver, input files and analysis scripts will be made available upon publication.

\section*{Declaration of competing interest}
The authors declare that they have no known competing financial interests or personal relationships that could have appeared to influence the work reported in this paper.

\section*{Acknowledgements}
The authors acknowledge computing time on LUMI via the project DeiC-DTU-N5-2026179, granted in the H2-2026 national call (case nr. 6288-00028B).  The authors acknowledge support from the Novo Nordisk Foundation Data Science Research Infrastructure 2022 Grant: A high-performance computing infrastructure for data-driven research on sustainable energy materials, Grant no. NNF22OC0078009. 
D.T., A.R.N.A., A.B. and I.E.C. acknowledge
the funding received from the European Union's Horizon Europe research and innovation programme under grant agreement No 101135537 (DECODE). Views and opinions expressed are however those of the author(s) only and do not necessarily reflect those of the European Union. Neither the European Union nor the granting authority can be held responsible for them.
R.S. and K.B.M. acknowledge support from the DTU President's Strategic Fund.
\bibliographystyle{elsarticle-num}
\bibliography{refs}

@article{aouichaoui2026, author = {Aouichaoui, Adem R. N. and Tisi, Davide and Castelli, Ivano E. and Bhowmik, Arghya}, title = {Machine learning potentials for electrified interfaces}, journal = {RSC Applied Interfaces}, volume = {3}, number = {6}, pages = {1820-1832}, year = {2026}, month = {11}, issn = {2755-3701}, doi = {10.1039/d6lf00149a}, url ={https://doi.org/10.1039/d6lf00149a},}

@article{tuckerman1992, title={Reversible multiple time scale molecular dynamics}, volume={97}, ISSN={1089-7690}, url={http://dx.doi.org/10.1063/1.463137}, DOI={10.1063/1.463137}, number={3}, journal={The Journal of Chemical Physics}, publisher={AIP Publishing}, author={Tuckerman, M. and Berne, B. J. and Martyna, G. J.}, year={1992}, month=Aug, pages={1990–2001} }

@article{anglada2003, title={Efficient mixed-force first-principles molecular dynamics}, volume={68}, ISSN={1095-3787}, url={http://dx.doi.org/10.1103/PhysRevE.68.055701}, DOI={10.1103/physreve.68.055701}, number={5}, journal={Physical Review E}, publisher={American Physical Society (APS)}, author={Anglada, Eduardo and Junquera, Javier and Soler, José M.}, year={2003}, month=Nov }

@article{steele2013, title={Communication: Multiple-timestep \textit{ab initio} molecular dynamics with electron correlation}, volume={139}, ISSN={1089-7690}, url={http://dx.doi.org/10.1063/1.4812568}, DOI={10.1063/1.4812568}, number={1}, journal={The Journal of Chemical Physics}, publisher={AIP Publishing}, author={Steele, Ryan P.}, year={2013}, month=July }

@article{luehr2014, title={Multiple time step integrators in \textit{ab initio} molecular dynamics}, volume={140}, ISSN={1089-7690}, url={http://dx.doi.org/10.1063/1.4866176}, DOI={10.1063/1.4866176}, number={8}, journal={The Journal of Chemical Physics}, publisher={AIP Publishing}, author={Luehr, Nathan and Markland, Thomas E. and Martínez, Todd J.}, year={2014}, month=Feb }

@article{kapil2016, title={Accurate molecular dynamics and nuclear quantum effects at low cost by multiple steps in real and imaginary time: Using density functional theory to accelerate wavefunction methods}, volume={144}, ISSN={1089-7690}, url={http://dx.doi.org/10.1063/1.4941091}, DOI={10.1063/1.4941091}, number={5}, journal={The Journal of Chemical Physics}, publisher={AIP Publishing}, author={Kapil, V. and VandeVondele, J. and Ceriotti, M.}, year={2016}, month=Feb }

@article{morrone2011, title={Efficient multiple time scale molecular dynamics: Using colored noise thermostats to stabilize resonances}, volume={134}, ISSN={1089-7690}, url={http://dx.doi.org/10.1063/1.3518369}, DOI={10.1063/1.3518369}, number={1}, journal={The Journal of Chemical Physics}, publisher={AIP Publishing}, author={Morrone, Joseph A. and Markland, Thomas E. and Ceriotti, Michele and Berne, B. J.}, year={2011}, month=Jan }

@article{ceriotti2010, title={Colored-Noise Thermostats à la Carte}, volume={6}, ISSN={1549-9626}, url={http://dx.doi.org/10.1021/ct900563s}, DOI={10.1021/ct900563s}, number={4}, journal={Journal of Chemical Theory and Computation}, publisher={American Chemical Society (ACS)}, author={Ceriotti, Michele and Bussi, Giovanni and Parrinello, Michele}, year={2010}, month=Mar, pages={1170–1180} }

@article{ceriotti2009, title={Langevin Equation with Colored Noise for Constant-Temperature Molecular Dynamics Simulations}, volume={102}, ISSN={1079-7114}, url={http://dx.doi.org/10.1103/PhysRevLett.102.020601}, DOI={10.1103/physrevlett.102.020601}, number={2}, journal={Physical Review Letters}, publisher={American Physical Society (APS)}, author={Ceriotti, Michele and Bussi, Giovanni and Parrinello, Michele}, year={2009}, month=Jan }

@article{liberatore2018, title={A Versatile Multiple Time Step Scheme for Efficient \textit{ab Initio} Molecular Dynamics Simulations}, volume={14}, ISSN={1549-9626}, url={http://dx.doi.org/10.1021/acs.jctc.7b01189}, DOI={10.1021/acs.jctc.7b01189}, number={6}, journal={Journal of Chemical Theory and Computation}, publisher={American Chemical Society (ACS)}, author={Liberatore, Elisa and Meli, Rocco and Rothlisberger, Ursula}, year={2018}, month=Apr, pages={2834–2842} }

@article{livoth2022, title={Using Machine Learning to Greatly Accelerate Path Integral
                    \textit{Ab Initio}
                    Molecular Dynamics}, volume={18}, ISSN={1549-9626}, url={http://dx.doi.org/10.1021/acs.jctc.1c01085}, DOI={10.1021/acs.jctc.1c01085}, number={2}, journal={Journal of Chemical Theory and Computation}, publisher={American Chemical Society (ACS)}, author={Li, Chenghan and Voth, Gregory A.}, year={2022}, month=Jan, pages={599–604} }

@article{mouvet2025, title={Machine learning-enhanced multiple time-step
                    \textit{ab initio}
                    molecular dynamics}, volume={163}, ISSN={1089-7690}, url={http://dx.doi.org/10.1063/5.0288262}, DOI={10.1063/5.0288262}, number={18}, journal={The Journal of Chemical Physics}, publisher={AIP Publishing}, author={Mouvet, François and Browning, Nicholas J. and Baudin, Pablo and Liberatore, Elisa and Rothlisberger, Ursula}, year={2025}, month=Nov }

@article{cattin2026, title={Accelerating Molecular Dynamics Simulations with Foundation Neural Network Models Using Multiple Time Steps and Distillation}, volume={17}, ISSN={1948-7185}, url={http://dx.doi.org/10.1021/acs.jpclett.5c03720}, DOI={10.1021/acs.jpclett.5c03720}, number={5}, journal={The Journal of Physical Chemistry Letters}, publisher={American Chemical Society (ACS)}, author={Cattin, Côme and Plé, Thomas and Adjoua, Olivier and Gouraud, Nicolaï and Lagardère, Louis and Piquemal, Jean-Philip}, year={2026}, month=Jan, pages={1288–1295} }

@article{gouraud2026, title={Faster Molecular Dynamics with Neural Network Potentials via Distilled Multiple Time-Stepping and Nonconservative Forces}, volume={22}, ISSN={1549-9626}, url={http://dx.doi.org/10.1021/acs.jctc.6c00653}, DOI={10.1021/acs.jctc.6c00653}, number={12}, journal={Journal of Chemical Theory and Computation}, publisher={American Chemical Society (ACS)}, author={Gouraud, Nicolaï and Cattin, Côme and Plé, Thomas and Adjoua, Olivier and Lagardère, Louis and Piquemal, Jean-Philip}, year={2026}, month=June, pages={5957–5967} }

@article{petmad2025, title={PET-MAD as a lightweight universal interatomic potential for advanced materials modeling}, volume={16}, ISSN={2041-1723}, url={http://dx.doi.org/10.1038/s41467-025-65662-7}, DOI={10.1038/s41467-025-65662-7}, number={1}, journal={Nature Communications}, publisher={Springer Science and Business Media LLC}, author={Mazitov, Arslan and Bigi, Filippo and Kellner, Matthias and Pegolo, Paolo and Tisi, Davide and Fraux, Guillaume and Pozdnyakov, Sergey and Loche, Philip and Ceriotti, Michele}, year={2025}, month=Nov }

@article{ipi3, title={i-PI 3.0: A flexible and efficient framework for advanced atomistic simulations}, volume={161}, ISSN={1089-7690}, url={http://dx.doi.org/10.1063/5.0215869}, DOI={10.1063/5.0215869}, number={6}, journal={The Journal of Chemical Physics}, publisher={AIP Publishing}, author={Litman, Yair and Kapil, Venkat and Feldman, Yotam M. Y. and Tisi, Davide and Begušić, Tomislav and Fidanyan, Karen and Fraux, Guillaume and Higer, Jacob and Kellner, Matthias and Li, Tao E. and Pós, Eszter S. and Stocco, Elia and Trenins, George and Hirshberg, Barak and Rossi, Mariana and Ceriotti, Michele}, year={2024}, month=Aug }

@article{deissenbeck2021, title={Dielectric Properties of Nanoconfined Water: A Canonical Thermopotentiostat Approach}, volume={126}, ISSN={1079-7114}, url={http://dx.doi.org/10.1103/PhysRevLett.126.136803}, DOI={10.1103/physrevlett.126.136803}, number={13}, journal={Physical Review Letters}, publisher={American Physical Society (APS)}, author={Deißenbeck, F. and Freysoldt, C. and Todorova, M. and Neugebauer, J. and Wippermann, S.}, year={2021}, month=Apr }

@article{deissenbeck2023, title={Dielectric Properties of Nanoconfined Water from \textit{Ab Initio} Thermopotentiostat Molecular Dynamics}, volume={19}, ISSN={1549-9626}, url={http://dx.doi.org/10.1021/acs.jctc.2c00959}, DOI={10.1021/acs.jctc.2c00959}, number={3}, journal={Journal of Chemical Theory and Computation}, publisher={American Chemical Society (ACS)}, author={Deißenbeck, Florian and Wippermann, Stefan}, year={2023}, month=Jan, pages={1035–1043} }

@article{sechi2025, title={First-Principles Molecular Dynamics with Potential and Charge Fluctuations Applied to Au(111) in Alkaline Solutions}, volume={21}, ISSN={1549-9626}, url={http://dx.doi.org/10.1021/acs.jctc.5c00406}, DOI={10.1021/acs.jctc.5c00406}, number={10}, journal={Journal of Chemical Theory and Computation}, publisher={American Chemical Society (ACS)}, author={Sechi, Renata and Kastlunger, Georg and Bhowmik, Arghya and Hansen, Heine Anton}, year={2025}, month=May, pages={5279–5290} }

@article{
doi:10.26434/chemrxiv.15009242/v1,
author = {Renata Sechi  and Ronan Gleeson  and Arghya Bhowmik  and Heine Anton Hansen },
title = {Influence of Electrode Potential on Biased Reaction Sampling: NVT, NVT$\Phi$ or $\mu$VT?},
journal = {ChemRxiv},
volume = {2026},
number = {0922},
pages = {},
year = {2026},
doi = {10.26434/chemrxiv.15009242/v1},
URL = {https://chemrxiv.org/doi/abs/10.26434/chemrxiv.15009242/v1},
eprint = {https://chemrxiv.org/doi/pdf/10.26434/chemrxiv.15009242/v1},
}

@article{kastlunger2018, title={Controlled-Potential Simulation of Elementary Electrochemical Reactions: Proton Discharge on Metal Surfaces}, volume={122}, ISSN={1932-7455}, url={http://dx.doi.org/10.1021/acs.jpcc.8b02465}, DOI={10.1021/acs.jpcc.8b02465}, number={24}, journal={The Journal of Physical Chemistry C}, publisher={American Chemical Society (ACS)}, author={Kastlunger, Georg and Lindgren, Per and Peterson, Andrew A.}, year={2018}, month=June, pages={12771–12781} }

@article{gpaw2024,
  title={{GPAW}: An open {P}ython package for electronic structure calculations},
  volume={160}, ISSN={1089-7690}, url={http://dx.doi.org/10.1063/5.0182685},
  DOI={10.1063/5.0182685}, number={9},
  journal={The Journal of Chemical Physics}, publisher={AIP Publishing},
  author={Mortensen, Jens J{\o}rgen and Larsen, Ask Hjorth and Kuisma, Mikael and Ivanov, Aleksei V. and Taghizadeh, Alireza and Peterson, Andrew and Haldar, Anubhab and Dohn, Asmus Ougaard and Sch{\"a}fer, Christian and J{\'o}nsson, Elvar {\"O}rn and Hermes, Eric D. and Nilsson, Fredrik Andreas and Kastlunger, Georg and Levi, Gianluca and J{\'o}nsson, Hannes and H{\"a}kkinen, Hannu and Fojt, Jakub and Kangsabanik, Jiban and S{\o}dequist, Joachim and Lehtom{\"a}ki, Jouko and Heske, Julian and Enkovaara, Jussi and Winther, Kirsten Tr{\o}strup and Dulak, Marcin and Melander, Marko M. and Ovesen, Martin and Louhivuori, Martti and Walter, Michael and Gjerding, Morten and Lopez-Acevedo, Olga and Erhart, Paul and Warmbier, Robert and W{\"u}rdemann, Rolf and Kaappa, Sami and Latini, Simone and Boland, Tara Maria and Bligaard, Thomas and Skovhus, Thorbj{\o}rn and Susi, Toma and Maxson, Tristan and Rossi, Tuomas and Chen, Xi and Schmerwitz, Yorick Leonard A. and Schi{\o}tz, Jakob and Olsen, Thomas and Jacobsen, Karsten Wedel and Thygesen, Kristian Sommer},
  year={2024}, month=mar
}

@article{gross2022, title={Ab Initio Simulations of Water/Metal Interfaces}, volume={122}, ISSN={1520-6890}, url={http://dx.doi.org/10.1021/acs.chemrev.1c00679}, DOI={10.1021/acs.chemrev.1c00679}, number={12}, journal={Chemical Reviews}, publisher={American Chemical Society (ACS)}, author={Groß, Axel and Sakong, Sung}, year={2022}, month=Jan, pages={10746–10776} }

@article{wang2025, title={Constant-Potential Machine Learning Force Field for the Electrochemical Interface}, volume={21}, ISSN={1549-9626}, url={http://dx.doi.org/10.1021/acs.jctc.5c00784}, DOI={10.1021/acs.jctc.5c00784}, number={15}, journal={Journal of Chemical Theory and Computation}, publisher={American Chemical Society (ACS)}, author={Wang, Ruoyu and Fang, Shaoheng and Huang, Qixing and Liu, Yuanyue}, year={2025}, month=July, pages={7628–7635} }

@article{zhu2025, title={Machine Learning Potential for Electrochemical Interfaces with Hybrid Representation of Dielectric Response}, volume={135}, ISSN={1079-7114}, url={http://dx.doi.org/10.1103/48ct-3jxm}, DOI={10.1103/48ct-3jxm}, number={1}, journal={Physical Review Letters}, publisher={American Physical Society (APS)}, author={Zhu, Jia-Xin and Cheng, Jun}, year={2025}, month=July }

@article{feng2025, title={Machine Learning Accelerated Finite-Field Simulations for Electrochemical Interfaces}, volume={5}, ISSN={2691-3704}, url={http://dx.doi.org/10.1021/jacsau.5c00792}, DOI={10.1021/jacsau.5c00792}, number={12}, journal={JACS Au}, publisher={American Chemical Society (ACS)}, author={Feng, Chaoqiang and Jiang, Bin}, year={2025}, month=Nov, pages={5939–5947} }

@article{bianchi2026, title={Electrified metal–water interfaces at constant potential: Data-efficient transfer learning for machine-learning-based molecular dynamics}, ISSN={2667-1417}, url={http://dx.doi.org/10.1016/j.esci.2026.100642}, DOI={10.1016/j.esci.2026.100642}, journal={eScience}, publisher={Elsevier BV}, author={Bianchi, Michele Giovanni and Fiorentin, Michele Re and Risplendi, Francesca and Pirri, Candido Fabrizio and Parrinello, Michele and Bonati, Luigi and Cicero, Giancarlo}, year={2026}, month=Sept, pages={100642} }

@article{bergmann2026, title={Erasing dielectric breakdown artifacts to machine-learn charged Pt–water interfaces}, volume={164}, ISSN={1089-7690}, url={http://dx.doi.org/10.1063/5.0323247}, DOI={10.1063/5.0323247}, number={17}, journal={The Journal of Chemical Physics}, publisher={AIP Publishing}, author={Bergmann, Nicolas and Reuter, Karsten and Hörmann, Nicolas G.}, year={2026}, month=May }

@article{pbe1996, title={Generalized Gradient Approximation Made Simple}, volume={77}, ISSN={1079-7114}, url={http://dx.doi.org/10.1103/PhysRevLett.77.3865}, DOI={10.1103/physrevlett.77.3865}, number={18}, journal={Physical Review Letters}, publisher={American Physical Society (APS)}, author={Perdew, John P. and Burke, Kieron and Ernzerhof, Matthias}, year={1996}, month=Oct, pages={3865–3868} }

@article{larsen2009, title={Localized atomic basis set in the projector augmented wave method}, volume={80}, ISSN={1550-235X}, url={http://dx.doi.org/10.1103/PhysRevB.80.195112}, DOI={10.1103/physrevb.80.195112}, number={19}, journal={Physical Review B}, publisher={American Physical Society (APS)}, author={Larsen, A. H. and Vanin, M. and Mortensen, J. J. and Thygesen, K. S. and Jacobsen, K. W.}, year={2009}, month=Nov }

@article{held2014, title={Simplified continuum solvent model with a smooth cavity based on volumetric data}, volume={141}, ISSN={1089-7690}, url={http://dx.doi.org/10.1063/1.4900838}, DOI={10.1063/1.4900838}, number={17}, journal={The Journal of Chemical Physics}, publisher={AIP Publishing}, author={Held, Alexander and Walter, Michael}, year={2014}, month=Nov }

@misc{macemp0,
  author = {Batatia, Ilyes and others},
  title = {A foundation model for atomistic materials chemistry},
  year = {2023},
  eprint = {2401.00096},
  archivePrefix = {arXiv},
  doi = {10.48550/arXiv.2401.00096},
  note = {TODO: replace with the journal version if published}
}

@article{10.1021/acs.chemrev.2c00097,
    author = {Wu, Jianzhong},
    title = {Understanding the Electric Double-Layer Structure,
Capacitance, and Charging Dynamics},
    journal = {Chemical Reviews},
    volume = {122},
    number = {12},
    pages = {10821-10859},
    year = {2022},
    month = {06},
    issn = {0009-2665},
    doi = {10.1021/acs.chemrev.2c00097},
    url = {https://doi.org/10.1021/acs.chemrev.2c00097},
    eprint = {https://pubs.acs.org/chreay/article-pdf/122/12/10821/3710047/cr2c00097.pdf},
}

@article{10.1021/acsami.5c16907,
    author = {Xu, Qixiang and Zhang, Kemeng and Wang, Xiaonan and Gong, Mengni and Zhang, Changsen and Liu, Panpan},
    title = {Electrical Double
Layer in Electrocatalysis: Definitions,
Characterization, and Influencing Factors},
    journal = {ACS Applied Materials \& Interfaces},
    volume = {17},
    number = {50},
    pages = {67415-67425},
    year = {2025},
    month = {12},
    issn = {1944-8244},
    doi = {10.1021/acsami.5c16907},
    url = {https://doi.org/10.1021/acsami.5c16907},
    eprint = {https://pubs.acs.org/aamick/article-pdf/17/50/67415/40642157/am5c16907.pdf},
}

@article{10.1021/acs.jctc.4c00671,
    author = {Chai, Ziwei and Luber, Sandra},
    title = {Grand Canonical Ensemble Approaches in CP2K for Modeling
Electrochemistry at Constant Electrode Potentials},
    journal = {Journal of Chemical Theory and Computation},
    volume = {20},
    number = {18},
    pages = {8214-8228},
    year = {2024},
    month = {09},
    issn = {1549-9618},
    doi = {10.1021/acs.jctc.4c00671},
    url = {https://doi.org/10.1021/acs.jctc.4c00671},
    eprint = {https://pubs.acs.org/jctcce/article-pdf/20/18/8214/1671247/ct4c00671.pdf},
}

@article{norskov2004origin,
  title={Origin of the overpotential for oxygen reduction at a fuel-cell cathode},
  author={N{\o}rskov, Jens Kehlet and Rossmeisl, Jan and Logadottir, Ashildur and Lindqvist, LRKJ and Kitchin, John R and Bligaard, Thomas and Jonsson, Hannes},
  journal={The Journal of Physical Chemistry B},
  volume={108},
  number={46},
  pages={17886--17892},
  year={2004},
  publisher={ACS Publications}
}

@article{liao2026selective,
  title={Selective Nitrate-to-Nitrite Electroreduction on Ag/Au Core-Shell Nanocubes},
  author={Liao, Qingdian and Sechi, Renata and Zhou, Jian and Gubanova, Elena L and Deville, Lewin and J{\"u}hrendt, Pantila and Sturm, Sebastian and Hanauske, Ludwig Maximilian and M{\"u}ller-Caspary, Knut and Bhowmik, Arghya and others},
  journal={ACS Catalysis},
  volume={16},
  number={20},
  pages={20404--20418},
  year={2026},
  publisher={ACS Publications}
}

@article{callen1951irreversibility,
  title={Irreversibility and generalized noise},
  author={Callen, Herbert B and Welton, Theodore A},
  journal={Physical Review},
  volume={83},
  number={1},
  pages={34},
  year={1951},
  publisher={APS}
}

@article{bondarenko2011pt,
  title={The Pt (111)/electrolyte interface under oxygen reduction reaction conditions: an electrochemical impedance spectroscopy study},
  author={Bondarenko, Alexander S and Stephens, Ifan EL and Hansen, Heine A and Perez-Alonso, Francisco J and Tripkovic, Vladimir and Johansson, Tobias P and Rossmeisl, Jan and N{\o}rskov, Jens K and Chorkendorff, Ib},
  journal={Langmuir},
  volume={27},
  number={5},
  pages={2058--2066},
  year={2011},
  publisher={ACS Publications}
}

@article{ZHANG2026101947,
title = {Electrode potentials in computational electrochemistry: Referencing, control and uncertainty},
journal = {Current Opinion in Electrochemistry},
volume = {60},
pages = {101947},
year = {2026},
issn = {2451-9103},
doi = {https://doi.org/10.1016/j.coelec.2026.101947},
url = {https://www.sciencedirect.com/science/article/pii/S2451910326001389},
author = {Chen-Yu Zhang and Zhengda He and Jing-Zhe Zhu and Shi-qi Teng and Zhenyu Li and Jun Cai and Yan-Xia Chen}}

@article{RENDONCALLE2018158,
title = {A brief review of the computational modeling of CO2 electroreduction on Cu electrodes},
journal = {Current Opinion in Electrochemistry},
volume = {9},
pages = {158-165},
year = {2018},
issn = {2451-9103},
doi = {https://doi.org/10.1016/j.coelec.2018.03.012},
url = {https://www.sciencedirect.com/science/article/pii/S2451910318300450},
author = {Alejandra Rendón-Calle and Santiago Builes and Federico Calle-Vallejo}
}

@article{chan2015,
  author  = {Chan, Karen and N{\o}rskov, Jens K.},
  title   = {Electrochemical Barriers Made Simple},
  journal = {J. Phys. Chem. Lett.},
  volume  = {6}, number = {14}, pages = {2663--2668},
  year    = {2015},
  doi     = {10.1021/acs.jpclett.5b01043}
}

@article{melander2019grand,
  title={Grand-canonical approach to density functional theory of electrocatalytic systems: Thermodynamics of solid-liquid interfaces at constant ion and electrode potentials},
  author={Melander, Marko M and Kuisma, Mikael J and Christensen, Thorbj{\o}rn Erik K{\o}ppen and Honkala, Karoliina},
  journal={The Journal of chemical physics},
  volume={150},
  number={4},
  year={2019},
  publisher={AIP Publishing}
}

@article{10.1063/1.4978411,
    author = {Sundararaman, Ravishankar and Goddard, William A., III and Arias, Tomas A.},
    title = {Grand canonical electronic density-functional theory: Algorithms and applications to electrochemistry},
    journal = {The Journal of Chemical Physics},
    volume = {146},
    number = {11},
    pages = {114104},
    year = {2017},
    month = {03},
    issn = {0021-9606},
    doi = {10.1063/1.4978411},
    url = {https://doi.org/10.1063/1.4978411},
    eprint = {https://pubs.aip.org/aip/jcp/article-pdf/doi/10.1063/1.4978411/16754492/114104_1_online.pdf},
}

@article{patel2025improved,
  title={Improved hydrogen evolution activity descriptors from first-principles electrochemical kinetics},
  author={Patel, Dipam Manish and Ghan, Simiam and Vishart, Andreas Lynge and Kastlunger, Georg},
  journal={Electrochimica Acta},
  pages={147476},
  year={2025},
  publisher={Elsevier}
}

@article{10.1021/acscatal.3c04224,
    author = {Casebolt DiDomenico, Rileigh and Levine, Kelsey and Bundschu, Colin and Reimanis, Laila and Arias, Tomas and Hanrath, Tobias},
    title = {Pulsing the Applied
Potential in Electrochemical CO2 Reduction Enhances the
C2 Activity by Modulating
the Dynamic Competitive Binding of *CO and *H},
    journal = {ACS Catalysis},
    volume = {14},
    number = {2},
    pages = {785-796},
    year = {2024},
    month = {01},
    issn = {2155-5435},
    doi = {10.1021/acscatal.3c04224},
    url = {https://doi.org/10.1021/acscatal.3c04224},
    eprint = {https://pubs.acs.org/accacs/article-pdf/14/2/785/12722174/cs3c04224.pdf},
}

@article{vaspsolpp,
    author = {Islam, S. M. Rezwanul and Khezeli, Foroogh and Ringe, Stefan and Plaisance, Craig},
    title = {An implicit electrolyte model for plane wave density functional theory exhibiting nonlinear response and a nonlocal cavity definition},
    journal = {The Journal of Chemical Physics},
    volume = {159},
    number = {23},
    pages = {234117},
    year = {2023},
    month = {12},
    issn = {0021-9606},
    doi = {10.1063/5.0176308},
    url = {https://doi.org/10.1063/5.0176308},
    eprint = {https://pubs.aip.org/aip/jcp/article-pdf/doi/10.1063/5.0176308/18266771/234117_1_5.0176308.pdf},
}

@article{mathew2014implicit,
  title={Implicit solvation model for density-functional study of nanocrystal surfaces and reaction pathways},
  author={Mathew, Kiran and Sundararaman, Ravishankar and Letchworth-Weaver, Kendra and Arias, TA and Hennig, Richard G},
  journal={The Journal of chemical physics},
  volume={140},
  number={8},
  year={2014},
  publisher={AIP Publishing}
}

@article{mathew2019implicit,
  title={Implicit self-consistent electrolyte model in plane-wave density-functional theory},
  author={Mathew, Kiran and Kolluru, VS and Mula, Srinidhi and Steinmann, Stephan N and Hennig, Richard G},
  journal={The Journal of chemical physics},
  volume={151},
  number={23},
  year={2019},
  publisher={AIP Publishing}
}

@article{10.1063/1.4907731,
    author = {Sundararaman, Ravishankar and Goddard, William A., III},
    title = {The charge-asymmetric nonlocally determined local-electric (CANDLE) solvation model},
    journal = {The Journal of Chemical Physics},
    volume = {142},
    number = {6},
    pages = {064107},
    year = {2015},
    month = {02},
    issn = {0021-9606},
    doi = {10.1063/1.4907731},
    url = {https://doi.org/10.1063/1.4907731},
    eprint = {https://pubs.aip.org/aip/jcp/article-pdf/doi/10.1063/1.4907731/14031231/064107_1_online.pdf},
}

@article{sundararaman2017jdftx,
  title={JDFTx: Software for joint density-functional theory},
  author={Sundararaman, Ravishankar and Letchworth-Weaver, Kendra and Schwarz, Kathleen A and Gunceler, Deniz and Ozhabes, Yalcin and Arias, Tom{\'a}s A},
  journal={SoftwareX},
  volume={6},
  pages={278--284},
  year={2017},
  publisher={Elsevier}
}

@article{surendralal2021impact,
  title={Impact of water coadsorption on the electrode potential of H-Pt (1 1 1)-liquid water interfaces},
  author={Surendralal, Sudarsan and Todorova, Mira and Neugebauer, Joerg},
  journal={Physical Review Letters},
  volume={126},
  number={16},
  pages={166802},
  year={2021},
  publisher={APS}
}

@article{surendralal2018first,
  title={First-principles approach to model electrochemical reactions: understanding the fundamental mechanisms behind Mg corrosion},
  author={Surendralal, Sudarsan and Todorova, Mira and Finnis, Michael W and Neugebauer, J{\"o}rg},
  journal={Physical Review Letters},
  volume={120},
  number={24},
  pages={246801},
  year={2018},
  publisher={APS}
}

@article{hossain2020reaction,
  title={Reaction mechanism and kinetics for CO2 reduction on nickel single atom catalysts from quantum mechanics},
  author={Hossain, Md Delowar and Huang, Yufeng and Yu, Ted H and Goddard III, William A and Luo, Zhengtang},
  journal={Nature communications},
  volume={11},
  number={1},
  pages={2256},
  year={2020},
  publisher={Nature Publishing Group UK, London}
}

@article{10.1063/1.4940796,
    author = {Bani-Hashemian, Mohammad Hossein and Brück, Sascha and Luisier, Mathieu and VandeVondele, Joost},
    title = {A generalized Poisson solver for first-principles device simulations},
    journal = {The Journal of Chemical Physics},
    volume = {144},
    number = {4},
    pages = {044113},
    year = {2016},
    month = {01},
    issn = {0021-9606},
    doi = {10.1063/1.4940796},
    url = {https://doi.org/10.1063/1.4940796},
    eprint = {https://pubs.aip.org/aip/jcp/article-pdf/doi/10.1063/1.4940796/13655665/044113_1_online.pdf},
}

@article{bigi_metatensor_2026,
  title = {metatensor and metatomic : {Foundational} libraries for interoperable atomistic machine learning},
  volume = {164},
  issn = {0021-9606, 1089-7690},
  shorttitle = {metatensor and metatomic},
  url = {https://pubs.aip.org/jcp/article/164/6/064113/3379260/metatensor-and-metatomic-Foundational-libraries},
  doi = {10.1063/5.0304911},
  language = {en},
  number = {6},
  urldate = {2026-06-23},
  journal = {The Journal of Chemical Physics},
  author = {Bigi, Filippo and Abbott, Joseph W. and Loche, Philip and Mazitov, Arslan and Tisi, Davide and Langer, Marcel F. and Goscinski, Alexander and Pegolo, Paolo and Chong, Sanggyu and Goswami, Rohit and Febrer, Pol and Chorna, Sofiia and Kellner, Matthias and Ceriotti, Michele and Fraux, Guillaume},
  month = feb,
  year = {2026},
  pages = {064113},
}

@article{Behler2007,
  title = {{Generalized Neural-Network Representation of High-Dimensional Potential-Energy Surfaces}},
  year = {2007},
  journal = {Physical Review Letters},
  author = {Behler, Jörg and Parrinello, Michele},
  number = {14},
  month = {4},
  pages = {146401},
  volume = {98},
  url = {https://link.aps.org/doi/10.1103/PhysRevLett.98.146401},
  doi = {10.1103/PhysRevLett.98.146401},
  issn = {0031-9007},
}

@misc{Bartok2015GaussianIntroduction,
  title = {{Gaussian approximation potentials: A brief tutorial introduction}},
  year = {2015},
  booktitle = {International Journal of Quantum Chemistry},
  author = {Bartõk, Albert P. and Cs{\'{a}}nyi, Gábor},
  number = {16},
  pages = {1051--1057},
  volume = {115},
  isbn = {1097-461X},
  doi = {10.1002/qua.24927},
  issn = {1097461X},
  arxivid = {1502.01366},
}

@article{biesiadecki1993,
  author = {Biesiadecki, Jeffrey J. and Skeel, Robert D.},
  title = {Dangers of multiple time step methods},
  journal = {J. Comput. Phys.}, volume = {109}, pages = {318--328}, year = {1993},
  doi = {10.1006/jcph.1993.1220}}

@article{ma2003,
  author = {Ma, Qun and Izaguirre, Jes{\'u}s A. and Skeel, Robert D.},
  title = {{Verlet-I/r-RESPA/Impulse} is limited by nonlinear instabilities},
  journal = {SIAM J. Sci. Comput.}, volume = {24}, pages = {1951--1973}, year = {2003},
  doi = {10.1137/S1064827501399833}}

@article{Hangaard2016,
    author = {Hansen, Martin
Hangaard and Rossmeisl, Jan},
    title = {pH in Grand Canonical Statistics of an Electrochemical
Interface},
    journal = {The Journal of Physical Chemistry C},
    volume = {120},
    number = {51},
    pages = {29135-29143},
    year = {2016},
    month = {12},
    issn = {1932-7447},
    doi = {10.1021/acs.jpcc.6b09019},
    url = {https://doi.org/10.1021/acs.jpcc.6b09019},
    eprint = {https://pubs.acs.org/jpccck/article-pdf/120/51/29135/8216096/jp6b09019.pdf},
}

@article{bartok_gaussian_2010,
  title = {Gaussian {Approximation} {Potentials}: {The} {Accuracy} of {Quantum} {Mechanics}, without the {Electrons}},
  volume = {104},
  issn = {0031-9007},
  doi = {10.1103/PhysRevLett.104.136403},
  number = {13},
  journal = {Physical Review Letters},
  author = {Bartók, Albert P. and Payne, Mike C and Kondor, Risi and Csányi, Gábor},
  month = apr,
  year = {2010},
  note = {ISBN: 0031-9007},
  pages = {136403},
}

@article{turk_reconstructions_2025,
  title = {Reconstructions and {Dynamics} of \${\textbackslash}beta\$ -{Lithium} {Thiophosphate} {Surfaces}},
  volume = {4},
  issn = {2768-5608},
  url = {https://link.aps.org/doi/10.1103/5hf9-hlj6},
  doi = {10.1103/5hf9-hlj6},
  language = {en},
  number = {3},
  urldate = {2025-10-28},
  journal = {PRX Energy},
  author = {Türk, Hanna and Tisi, Davide and Ceriotti, Michele},
  month = aug,
  year = {2025},
  pages = {033010},
}

@article{deringer_machine_2017,
  title = {Machine learning based interatomic potential for amorphous carbon},
  volume = {95},
  number = {9},
  journal = {Physical Review B},
  publisher = {APS},
  author = {Deringer, Volker L and Csányi, Gábor},
  year = {2017},
  pages = {094203},
}

@article{PhysRevE.70.021506,
  title = {Diffuse-charge dynamics in electrochemical systems},
  author = {Bazant, Martin Z. and Thornton, Katsuyo and Ajdari, Armand},
  journal = {Phys. Rev. E},
  volume = {70},
  issue = {2},
  pages = {021506},
  numpages = {24},
  year = {2004},
  month = {Aug},
  publisher = {American Physical Society},
  doi = {10.1103/PhysRevE.70.021506},
  url = {https://link.aps.org/doi/10.1103/PhysRevE.70.021506}
}

@article{
doi:10.1126/science.adu5781,
author = {Alessandro Greco  and Sho Imoto  and Ellen H. G. Backus  and Yuki Nagata  and Johannes Hunger  and Mischa Bonn },
title = {Ultrafast aqueous electric double layer dynamics},
journal = {Science},
volume = {388},
number = {6745},
pages = {405-410},
year = {2025},
doi = {10.1126/science.adu5781},
URL = {https://www.science.org/doi/abs/10.1126/science.adu5781},
eprint = {https://www.science.org/doi/pdf/10.1126/science.adu5781}}

@article{li2019situ,
  title={In situ probing electrified interfacial water structures at atomically flat surfaces},
  author={Li, Chao-Yu and Le, Jia-Bo and Wang, Yao-Hui and Chen, Shu and Yang, Zhi-Lin and Li, Jian-Feng and Cheng, Jun and Tian, Zhong-Qun},
  journal={Nature materials},
  volume={18},
  number={7},
  pages={697--701},
  year={2019},
  publisher={Nature Publishing Group UK, London}
}

@article{10.1021/acs.jpcc.0c11089,
    author = {Li, Peng and Huang, Jun and Hu, Youcheng and Chen, Shengli},
    title = {Establishment of the Potential of Zero Charge of Metals
in Aqueous Solutions: Different Faces of Water Revealed by Ab Initio
Molecular Dynamics Simulations},
    journal = {The Journal of Physical Chemistry C},
    volume = {125},
    number = {7},
    pages = {3972-3979},
    year = {2021},
    month = {02},
       issn = {1932-7447},
    doi = {10.1021/acs.jpcc.0c11089},
    url = {https://doi.org/10.1021/acs.jpcc.0c11089},
    eprint = {https://pubs.acs.org/jpccck/article-pdf/125/7/3972/17566261/jp0c11089.pdf},
}

@article{
doi:10.1126/sciadv.abb1219,
author = {Jia-Bo Le  and Qi-Yuan Fan  and Jie-Qiong Li  and Jun Cheng },
title = {Molecular origin of negative component of Helmholtz capacitance at electrified Pt(111)/water interface},
journal = {Science Advances},
volume = {6},
number = {41},
pages = {eabb1219},
year = {2020},
doi = {10.1126/sciadv.abb1219},
URL = {https://www.science.org/doi/abs/10.1126/sciadv.abb1219},
eprint = {https://www.science.org/doi/pdf/10.1126/sciadv.abb1219}}

@article{10.1039/d1sc00354b,
    author = {Goldsmith, Zachary K. and Calegari Andrade, Marcos F. and Selloni, Annabella},
    title = {Effects of applied voltage on water at a gold electrode interface from ab initio molecular dynamics},
    journal = {Chemical Science},
    volume = {12},
    number = {16},
    pages = {5865-5873},
    year = {2021},
    month = {04},
    issn = {2041-6520},
    doi = {10.1039/d1sc00354b},
    url = {https://doi.org/10.1039/d1sc00354b},
    eprint = {https://pubs.rsc.org/sc/article-pdf/12/16/5865/8149795/d1sc00354b.pdf},
}

@article{hansen_surface_2008,
  title = {Surface {Pourbaix} diagrams and oxygen reduction activity of {Pt}, {Ag} and {Ni}(111) surfaces studied by {DFT}},
  volume = {10},
  issn = {1463-9076, 1463-9084},
  url = {https://pubs.rsc.org/cp/article/10/25/3722-3730/97315},
  doi = {10.1039/b803956a},
  language = {en},
  number = {25},
  urldate = {2026-12-29},
  journal = {Physical Chemistry Chemical Physics},
  author = {Hansen, Heine A. and Rossmeisl, Jan and Nørskov, Jens K.},
  year = {2008},
  pages = {3722},
}

@article{allesch_first_2004,
  title = {A first principles simulation of rigid water},
  volume = {120},
  issn = {0021-9606, 1089-7690},
  url = {https://pubs.aip.org/jcp/article/120/11/5192/534333/A-first-principles-simulation-of-rigid-water},
  doi = {10.1063/1.1647529},
  language = {en},
  number = {11},
  urldate = {2026-12-29},
  journal = {The Journal of Chemical Physics},
  author = {Allesch, Markus and Schwegler, Eric and Gygi, François and Galli, Giulia},
  month = mar,
  year = {2004},
  pages = {5192--5198},
}

@article{leung_ab_2006,
  title = {Ab initio rigid water: {Effect} on water structure, ion hydration, and thermodynamics},
  volume = {8},
  issn = {1463-9076, 1463-9084},
  shorttitle = {Ab initio rigid water},
  url = {https://pubs.rsc.org/cp/article/8/18/2153-2162/74192},
  doi = {10.1039/b515126k},
  language = {en},
  number = {18},
  urldate = {2026-12-29},
  journal = {Physical Chemistry Chemical Physics},
  author = {Leung, Kevin and Rempe, Susan B.},
  year = {2006},
  pages = {2153},
}

@article{guymon_effects_2003,
  title = {Effects of solvent model flexibility on aqueous electrolyte behavior between electrodes},
  volume = {118},
  issn = {0021-9606, 1089-7690},
  url = {https://pubs.aip.org/jcp/article/118/22/10195/185672/Effects-of-solvent-model-flexibility-on-aqueous},
  doi = {10.1063/1.1571056},
  language = {en},
  number = {22},
  urldate = {2026-12-29},
  journal = {The Journal of Chemical Physics},
  author = {Guymon, Clint G. and Hunsaker, Matthew L. and Harb, John N. and Henderson, Douglas and Rowley, Richard L.},
  month = jun,
  year = {2003},
  pages = {10195--10202},
}

@article{karlberg_estimations_2007,
  title = {Estimations of electric field effects on the oxygen reduction reaction based on the density functional theory},
  volume = {9},
  issn = {1463-9076, 1463-9084},
  url = {https://pubs.rsc.org/cp/article/9/37/5158-5161/96553},
  doi = {10.1039/b705938h},
  language = {en},
  number = {37},
  urldate = {2026-12-29},
  journal = {Physical Chemistry Chemical Physics},
  author = {Karlberg, G. S. and Rossmeisl, J. and Nørskov, J. K.},
  year = {2007},
  pages = {5158},
}

@article{kristoffersen_oh_2018,
  title = {{OH} formation and {H}$_{\textrm{2}}$ adsorption at the liquid water–{Pt}(111) interface},
  volume = {9},
  issn = {2041-6520, 2041-6539},
  url = {https://pubs.rsc.org/sc/article/9/34/6912-6921/622155},
  doi = {10.1039/C8SC02495B},
  language = {en},
  number = {34},
  urldate = {2026-12-29},
  journal = {Chemical Science},
  author = {Kristoffersen, Henrik H. and Vegge, Tejs and Hansen, Heine Anton},
  year = {2018},
  pages = {6912--6921},
}

@article{qin_cation-coordinated_2023,
  title = {Cation-{Coordinated} {Inner}-{Sphere} {CO}$_{\textrm{2}}$ {Electroreduction} at {Au}–{Water} {Interfaces}},
  volume = {145},
  copyright = {https://doi.org/10.15223/policy-029},
  issn = {0002-7863, 1520-5126},
  url = {https://pubs.acs.org/doi/10.1021/jacs.2c11643},
  doi = {10.1021/jacs.2c11643},
  language = {en},
  number = {3},
  urldate = {2026-12-29},
  journal = {Journal of the American Chemical Society},
  author = {Qin, Xueping and Vegge, Tejs and Hansen, Heine Anton},
  month = jan,
  year = {2023},
  pages = {1897--1905},
}

@article{sulpizi_atomistic_2027,
  title = {Atomistic simulations of electrochemical systems with machine learning potentials},
  volume = {585},
  issn = {00134686},
  url = {https://linkinghub.elsevier.com/retrieve/pii/S0013468626024321},
  doi = {10.1016/j.electacta.2026.150555},
  language = {en},
  urldate = {2026-12-30},
  journal = {Electrochimica Acta},
  author = {Sulpizi, Marialore and Behler, Jörg},
  month = feb,
  year = {2027},
  pages = {150555},
}

@article{bergmann_machine_2025,
  title = {Machine {Learning} the {Energetics} of {Electrified} {Solid}-{Liquid} {Interfaces}},
  volume = {135},
  issn = {0031-9007, 1079-7114},
  url = {https://link.aps.org/doi/10.1103/lm64-m3bn},
  doi = {10.1103/lm64-m3bn},
  language = {en},
  number = {14},
  urldate = {2026-12-30},
  journal = {Physical Review Letters},
  author = {Bergmann, Nicolas and Bonnet, Nicéphore and Marzari, Nicola and Reuter, Karsten and Hörmann, Nicolas G.},
  month = sep,
  year = {2025},
  pages = {146201},
}

@article{rossi_learning_2025,
  title = {Learning the {Electrostatic} {Response} of the {Electron} {Density} through a {Symmetry}-{Adapted} {Vector} {Field} {Model}},
  volume = {16},
  copyright = {https://doi.org/10.15223/policy-029},
  issn = {1948-7185, 1948-7185},
  url = {https://pubs.acs.org/doi/10.1021/acs.jpclett.5c00165},
  doi = {10.1021/acs.jpclett.5c00165},
  language = {en},
  number = {9},
  urldate = {2026-12-30},
  journal = {The Journal of Physical Chemistry Letters},
  author = {Rossi, Mariana and Rossi, Kevin and Lewis, Alan M. and Salanne, Mathieu and Grisafi, Andrea},
  month = mar,
  year = {2025},
  pages = {2326--2332},
}

@misc{brezina_electrochemical_2026,
  title = {Electrochemical {Molecular} {Dynamics} within the {Finite}-{Field} {Framework}},
  url = {http://arxiv.org/abs/2610.23291},
  doi = {10.48550/arXiv.2610.23291},
  urldate = {2026-12-30},
  publisher = {arXiv},
  author = {Brezina, Krystof and Ahrens-Iwers, Ludwig and Rossi, Mariana},
  month = oct,
  year = {2026},
  note = {arXiv:2610.23291 [physics.chem-ph]},
}

@article{stocco_electric-field_2025,
  title = {Electric-field driven nuclear dynamics of liquids and solids from a multi-valued machine-learned dipolar model},
  volume = {11},
  issn = {2057-3960},
  url = {https://www.nature.com/articles/s41524-025-01751-x},
  doi = {10.1038/s41524-025-01751-x},
  language = {en},
  number = {1},
  urldate = {2026-12-30},
  journal = {npj Computational Materials},
  author = {Stocco, Elia and Carbogno, Christian and Rossi, Mariana},
  month = oct,
  year = {2025},
  pages = {304},
}

@article{de_kam_modeling_2026,
  title = {Modeling the inner electric double layer using short-range machine learning potentials: {A} critical assessment},
  volume = {165},
  issn = {0021-9606, 1089-7690},
  shorttitle = {Modeling the inner electric double layer using short-range machine learning potentials},
  url = {https://pubs.aip.org/jcp/article/165/18/184709/3408460/Modeling-the-inner-electric-double-layer-using},
  doi = {10.1063/5.0359674},
  language = {en},
  number = {18},
  urldate = {2026-12-30},
  journal = {The Journal of Chemical Physics},
  author = {De Kam, Lucas B. T. and Zhu, Jia-Xin and Mathanker, Ankit and Doblhoff-Dier, Katharina and Govindarajan, Nitish},
  month = nov,
  year = {2026},
  pages = {184709},
}

@article{van_gunsteren_algorithms_1977,
  title = {Algorithms for macromolecular dynamics and constraint dynamics},
  volume = {34},
  issn = {0026-8976, 1362-3028},
  url = {http://www.tandfonline.com/doi/abs/10.1080/00268977700102571},
  doi = {10.1080/00268977700102571},
  language = {en},
  number = {5},
  urldate = {2026-12-31},
  journal = {Molecular Physics},
  author = {Van Gunsteren, W.F. and Berendsen, H.J.C.},
  month = nov,
  year = {1977},
  pages = {1311--1327},
}

@article{watanabe_dynamics_1993,
  title = {Dynamics of molecules with internal degrees of freedom by multiple time-step methods},
  volume = {99},
  issn = {0021-9606, 1089-7690},
  url = {https://pubs.aip.org/jcp/article/99/10/8063/818402/Dynamics-of-molecules-with-internal-degrees-of},
  doi = {10.1063/1.465633},
  language = {en},
  number = {10},
  urldate = {2026-12-31},
  journal = {The Journal of Chemical Physics},
  author = {Watanabe, Masakatsu and Karplus, Martin},
  month = nov,
  year = {1993},
  pages = {8063--8074},
}

@article{wang_ion-modulated_2026,
  title = {Ion-modulated structure, proton transfer, and capacitance in the {Pt}-water electric double layer},
  volume = {12},
  issn = {2057-3960},
  url = {https://www.nature.com/articles/s41524-026-02230-7},
  doi = {10.1038/s41524-026-02230-7},
  language = {en},
  number = {1},
  urldate = {2026-12-30},
  journal = {npj Computational Materials},
  author = {Wang, Xiaoyu and Chen, Junmin and Zeng, Zezhu and Stein, Frederick and Lim, Junho and Cheng, Bingqing},
  month = jul,
  year = {2026},
  pages = {371},
}

\end{document}